\documentclass[prl,twocolumn,superscriptaddress,amssymb]{revtex4-2}

\usepackage[utf8]{inputenc}

\usepackage{amsmath}
\usepackage{graphicx} % Required for inserting images
\usepackage[hypertexnames=false]{hyperref} % Required for linking to references
\usepackage{xcolor}
\usepackage[globalcitecopy]{bibunits}

\begin{document}

\title{Efficient ground-state search of fully connected spin glasses with memcomputing} 

\author{Valerian Demaurex}
\email{vademaurex@ucsd.edu}
\affiliation{Department of Physics, University of California San Diego, La Jolla, CA 92093, USA}

\author{Chesson Sipling}
\email{csipling@ucsd.edu}
\affiliation{Department of Physics, University of California San Diego, La Jolla, CA 92093, USA}

\author{Massimiliano Di Ventra}
\email{diventra@physics.ucsd.edu}
\affiliation{Department of Physics, University of California San Diego, La Jolla, CA 92093, USA}

\begin{abstract}
Finding the ground state(s) of spin glasses is a notoriously difficult problem due to both spin frustration and disorder, which create a nonconvex energy landscape with a massive number of nearly degenerate local minima. Here, we show that the memcomputing approach circumvents this problem by transforming these local minima into saddle points while preserving the global ones, and by creating memory-induced long-range correlations in the spin variables. We apply this approach to finding the ground state of fully connected Ising spin glasses with planted solutions. We find that the median number of integration steps to reach a ground state scales polynomially with the number of spins, up to the sizes tested. For the same instances, both parallel tempering and the dynamical Ising machines tested scale exponentially. These results then provide a blueprint for using memory-driven collective dynamics to navigate efficiently the nonconvex energy landscapes typically encountered in a wide variety of physical systems.

\end{abstract}

\maketitle

Finding the ground state(s) of spin glasses is, in general, a very hard optimization problem~\cite{barahonaComputationalComplexityIsing1982,lucasIsingFormulationsMany2014}. In these frustrated systems, competing interactions create nonconvex energy landscapes that challenge traditional approaches. Local methods based on individual energy-lowering spin flips can easily become trapped in local minima, while reaching lower energies may require crossing barriers or coordinating flips of many spins~\cite{binderSpinGlassesExperimental1986,bellittiEntropicBarriersReason2021}. Established stochastic methods for ground-state search include simulated annealing (SA)~\cite{kirkpatrickOptimizationSimulatedAnnealing1983} and parallel tempering (PT)~\cite{hukushimaExchangeMonteCarlo1996}. Dynamical Ising machines seek to accelerate this search by exploiting nonlinear dynamics, either in physical devices or through numerical simulations~\cite{mcmahonFullyProgrammable100spin2016,mohseniIsingMachinesHardware2022,hopfieldComputingNeuralCircuits1986,wangSolvingCombinatorialOptimisation2021,kalininGlobalOptimizationSpin2018}. Examples of Ising machines include simulated bifurcation (SB)~\cite{gotoCombinatorialOptimizationSimulating2019,gotoHighperformanceCombinatorialOptimization2021} and chaotic amplitude control (CAC)~\cite{leleuDestabilizationLocalMinima2019,leleuScalingAdvantageChaotic2021}~\footnote{The CAC solver used here shares the cubic spin dynamics of a standard coherent Ising machine model and adds one feedback variable per spin. See Ghimenti {\it et~al.}~\cite{ghimentiGeometryDynamicsAnnealed2026} for a study of coherent Ising machines on the same spin glass instances of the present work.}. Despite somewhat improving on SA and PT, these Ising machines still suffer from the presence of a large number of local minima. Therefore, finding the ground state(s) of Ising spin glasses still requires exponential time. In this Letter, we instead show that the memcomputing approach~\cite{diventraMemComputingFundamentalsApplications2022} can efficiently navigate these nonconvex landscapes and outperform PT and Ising machines, such as SB and CAC, on hard Ising spin-glass instances. 

Memcomputing is a physics-based approach to computation that uses memory (time nonlocality) as a computational resource; see, e.g.,~\cite{diventraMemComputingFundamentalsApplications2022}. The strategy to tackle a generic problem within the memcomputing paradigm is simple. The original variables, such as the discrete spin variables of an Ising spin glass, which take only the values $-1$ and $+1$, are first transformed into continuous variables taking all values between these two extrema. Typically, this new dynamical system still has a massive number of local minima that obfuscate the global one(s). In order to eliminate these local minima (by transforming them into saddle points) while preserving the global ones, these continuous variables are then coupled to auxiliary memory variables that evolve on a slower time scale. The memory variables retain information about past spin configurations, while the coupled equations depend only on the current spin and memory variables. This coupling can generate dynamical long-range correlations in the spin dynamics across the system~\cite{siplingMemoryinducedLongrangeOrder2025a}. It is then the combined absence of local minima and emergence of dynamical long-range order that renders the ground-state search efficient in the extended spin-memory phase space~\cite{diventraMemComputingFundamentalsApplications2022}.

Here, we show that a simple set of memcomputing equations of motion for the coupled spin-memory system finds the ground state of fully connected Ising spin glasses with planted solutions in a number of steps that scales as a power law with system size up to the sizes tested. In contrast, for the same instances, PT and the SB and CAC Ising machines scale exponentially. We have chosen fully connected Ising models since they are established benchmarks for a range of optimization approaches, including coherent Ising machines~\cite{hamerlyExperimentalInvestigationPerformance2019a,gotoHighperformanceCombinatorialOptimization2021,leleuScalingAdvantageChaotic2021}. It is only when the rate of change of the memory variables exceeds a certain threshold that the memcomputing dynamics transition into an exponential search for the ground state, with this transition appearing to be continuous. These results demonstrate that memory-driven collective dynamics are of great help in navigating efficiently the nonconvex energy landscapes typically encountered in a wide variety of physical systems.

\begin{figure*}[t]
\centering
\makebox[\textwidth][l]{\hspace*{-2mm}\includegraphics[width=\textwidth]{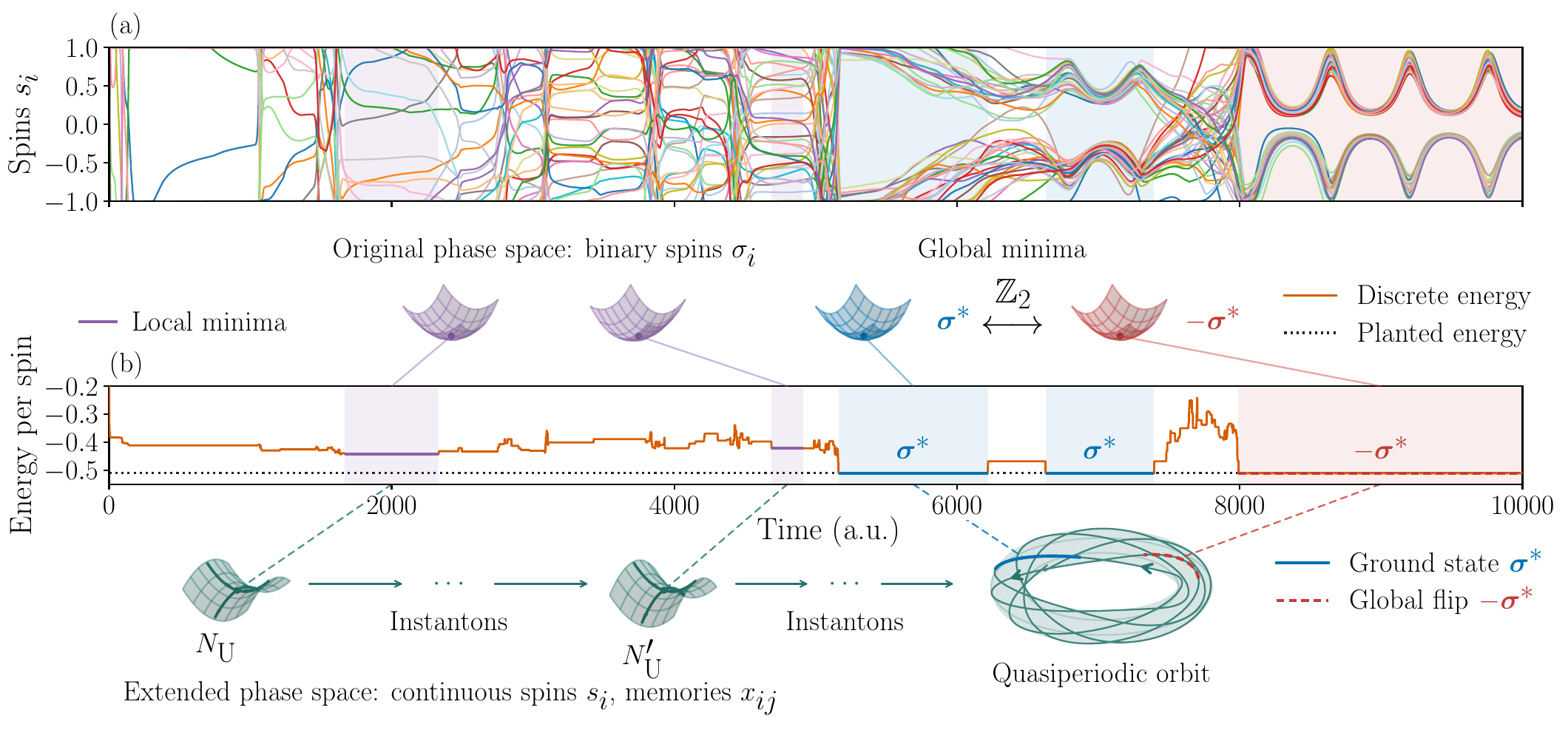}}
\caption{\textbf{Collective spin-memory dynamics and phase-space interpretation.} Memcomputing dynamics for a representative instance with \(N=50\) variables and memory rate \(\gamma=0.001\) in Eq.~(\ref{eq:spin-memory-dynamics-1}). (a) Continuous spin trajectories. (b) Discrete energy per spin, obtained from the signs of the continuous spins. Purple highlights two examples of local minima of the original Hamiltonian stable against every single-spin flip. Solid blue and dashed red identify visits to the two ground states. The dotted line marks the planted ground-state energy. Shaded intervals connect these configurations to the trajectories in (a). Above the energy panel, schematics of two local minima and the symmetry-related ground states \(\boldsymbol{\sigma}^{*}\) and \(-\boldsymbol{\sigma}^{*}\) are shown. Below the energy panel, the proposed interpretation of the dynamics in the extended spin-memory phase space is shown, where instantonic transitions between saddle points with decreasing numbers of unstable directions, \(N_{\mathrm U}>N_{\mathrm U}'\), are followed by motion along a quasiperiodic orbit.}
\label{fig:collective-spin-dynamics}
\end{figure*}

{\it Ising spin glasses and memcomputing dynamics---}We consider an Ising model of \(N\) binary spins \(\sigma_i\in\{-1,+1\}\) on a fully connected graph, with no external field and Hamiltonian
\begin{equation}
H(\boldsymbol{\sigma})=-\sum_{i<j}J_{ij}\sigma_i\sigma_j,
\label{eq:ising-hamiltonian}
\end{equation}
where the coupling constants \(J_{ij}\in\mathbb{R}\) satisfy \(J_{ij}=J_{ji}\) and \(J_{ii}=0\). The optimization problem is to find the binary spin configuration that minimizes \(H\). The Hamiltonian has a global \(\mathbb{Z}_2\) symmetry under spin reversal. We draw the couplings from the ensemble of fully connected Ising spin glasses with a planted ground state introduced in Ref.~\cite{hamzeWishartPlantedEnsemble2020}.\footnote{For the planted instances studied here with equal numbers of constraints and spins (\(\alpha=1\)), the standard semidefinite relaxation is exact and can be solved to prescribed accuracy in polynomial time~\cite{vandenbergheSemidefiniteProgramming1996}.} These instances have only two ground states related by the global \(\mathbb{Z}_2\) symmetry, \(\boldsymbol{\sigma}^{*}\) and \(-\boldsymbol{\sigma}^{*}\), lying energetically close to a large number of local minima. More details on how the instances are generated are reported in the \hyperref[sec:endmatter-instances]{End Matter}. 

We then follow the memcomputing strategy we have outlined above, which has been employed in other types of optimization problems~\cite{peiNonequilibriumCriticalityEfficient2022a,siplingMemoryinducedLongrangeOrder2025a}, and adapt it to fully connected Ising models. We associate each binary spin with a continuous variable \(s_i\in[-1,1]\) and introduce a symmetric memory variable \(x_{ij}=x_{ji}\in[0,1]\) for each interaction, with \(x_{ii}=0\). The spins and memory variables evolve according to
\begin{align}
\dot{s}_i
&=\sum_{j\ne i}J_{ij}s_j
-\frac{\kappa}{\sqrt{N}}s_i\sum_{j\ne i}|J_{ij}|x_{ij}, \quad s_i\in [-1,1]\label{eq:spin-memory-dynamics} \\
\dot{x}_{ij}
&=\frac{\gamma}{N}
\left[\operatorname{sgn}(J_{ij})s_i s_j-\frac{1}{\sqrt{N}}\right],
\quad x_{ij}\in [0,1].\label{eq:spin-memory-dynamics-1}
\end{align}

\begin{figure*}[t]
\centering
\makebox[\textwidth][l]{\hspace*{-2mm}\includegraphics[width=\textwidth]{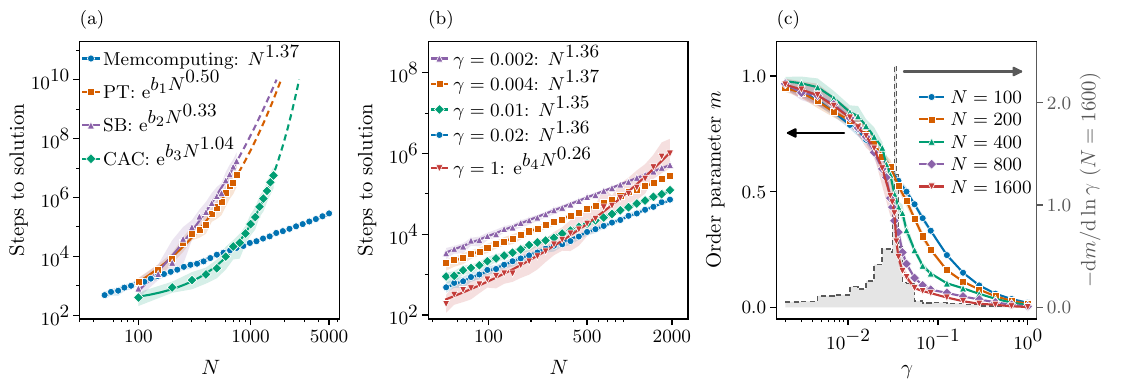}}
\caption{\textbf{Ground-state search and memory-rate dependence.} (a,b) Median steps to reach a ground state in a batch of 100 fully connected Ising spin-glass instances as a function of size. Markers show medians, and shaded bands span the 25th--75th percentiles. (a) Comparison of the memcomputing dynamics, Eqs.~(\ref{eq:spin-memory-dynamics}) and~(\ref{eq:spin-memory-dynamics-1}), with \(\gamma=0.02\), parallel tempering with an adaptive temperature ladder (PT), and the Ising machines simulated bifurcation (SB) and chaotic amplitude control (CAC). (b) The memcomputing dynamics for five selected values of the memory rate \(\gamma\). In (a,b), solid curves show power-law fits for the memcomputing dynamics and exponential fits of the form \(A\exp(b_iN^{p_i})\) with \((b_1,b_2,b_3,b_4)=(0.474,2.41,0.00455,1.83)\) for PT, SB, CAC, and \(\gamma=1\), respectively. Full fit parameters are given in the Supplemental Material (SM)~\cite{supplementalMaterial} (Table~\ref{tab:scaling-fits}). Dashed curves in (a) extrapolate the fits beyond their measured ranges, assuming the fitted trends persist. The $\gamma = 0.02$ curves in (a) and (b) share data but have slightly different fitted exponents because (a) includes larger sizes. (c) Candidate order parameter \(m=R_0/(\gamma\mu)\), where \(\mu\) is the mean number of steps to first reach a ground state and \(R_0\) is the small-\(\gamma\) limit of \(\gamma\mu\), estimated by linear extrapolation. Colored bands show 95\% confidence intervals. Panel (c) uses an integration timestep \(\Delta t=0.25\). The gray curve and the shaded area under it show \(-\mathrm{d}m/\mathrm{d}\ln\gamma\) for \(N=1600\) (right axis), computed using finite differences.}
\label{fig:scaling-comparison}
\end{figure*}

The spin equation combines a gradient term [first term on the right-hand side of Eq.~(\ref{eq:spin-memory-dynamics})] with memory-dependent damping that reduces the spin amplitudes [second term on the RHS of Eq.~(\ref{eq:spin-memory-dynamics})]. The factor \(N^{-1/2}\) in Eq.~(\ref{eq:spin-memory-dynamics}) multiplying the damping term ensures that its scaling with system size is similar to that of the gradient term. The memories grow when \(\operatorname{sgn}(J_{ij})s_i s_j\) exceeds \(N^{-1/2}\) and decrease below this threshold, subject to their bounds. Unless stated otherwise, we fix \(\kappa=50\), so that the coefficient \(\kappa/\sqrt N\) is of order one over the investigated size range. The memory-rate parameter \(\gamma>0\) is the only adjustable coefficient. The motivation for the choice of these equations and the size-dependent factors \(N^{-1}\) and \(N^{-1/2}\) in Eq.~(\ref{eq:spin-memory-dynamics-1}) is discussed in the \hyperref[sec:endmatter-equations]{End Matter}. We initialize the spins independently and uniformly in \([-1,1]\), with all memory variables set to zero. Unless stated otherwise, we integrate our spin-memory equations using forward Euler with a constant timestep \(\Delta t=0.5\), clipping the spins and memories to \([-1,1]\) and \([0,1]\), respectively, after each update~\footnote{Digital memcomputing machines can tolerate substantial discretization noise. This robustness can be traced to the topological nature of instantonic dynamics, provided numerical integration does not introduce additional local minima, which is the case for the forward Euler scheme~\cite{zhangDirectedPercolationNumerical2021}. Here, despite a relatively large timestep, the ground-state search of the reported benchmarks is successful.}. Binary configurations are obtained as \(\sigma_i=\operatorname{sgn}(s_i)\), with \(\sigma_i=+1\) when \(s_i=0\). Following Hamze {\it et~al.}~\cite{hamzeWishartPlantedEnsemble2020}, we identify successful solutions using the criterion \(H(\boldsymbol{\sigma})-H(\boldsymbol{\sigma}^{*})<10^{-7}\), allowing for floating-point roundoff, with $H(\boldsymbol{\sigma}^{*})$ the Hamiltonian in Eq.~(\ref{eq:ising-hamiltonian}) evaluated at the ground state $\boldsymbol{\sigma}^{*}$. In all reported scaling benchmarks, the configuration first satisfying this criterion coincided exactly with the planted configuration up to global spin reversal.

{\it Collective spin dynamics---}Figure~\ref{fig:collective-spin-dynamics} illustrates our memcomputing dynamics for an instance with \(N=50\) variables and \(\gamma=0.001\). The continuous spin trajectories shown in Fig.~\ref{fig:collective-spin-dynamics}(a) display intervals of relatively slow evolution interrupted by collective spin transitions. The signs of the continuous spins define the binary configurations whose energy per spin is shown in Fig.~\ref{fig:collective-spin-dynamics}(b).

The two configurations highlighted in purple provide examples of local minima of the original binary Hamiltonian~(\ref{eq:ising-hamiltonian}), which correspond to the cases in which flipping any individual spin increases the configuration's energy. However, this stability does not imply stability in the extended phase space of continuous spins and memories. As the memories evolve, they modify the forces acting on the spins, allowing the system to leave these configurations through collective transitions. As shown in Fig.~\ref{fig:collective-spin-dynamics}(b), the discrete energy temporarily increases during transitions between configurations. After several such transitions, the system reaches a ground state.

These collective transitions can be interpreted using supersymmetric topological field theory~\cite{diventraTopologicalFieldTheory2017}. In that description, the approach to a solution proceeds through instantons connecting critical points (saddle points) with progressively fewer unstable directions~\cite{diventraMemComputingFundamentalsApplications2022}. Each such transition removes at least one unstable direction, so the number of transitions in this sequence cannot exceed the number of dynamical variables~\cite{diventraDigitalMemcomputingLogic2019}. Since the time spent near saddles and between them is bounded, and the number of dynamical variables grows at most polynomially with problem size, this argument provides a physical motivation for efficient search~\cite{diventraMemComputingFundamentalsApplications2022}. Figure~\ref{fig:collective-spin-dynamics}(b) illustrates the distinction between the discrete energy landscape and a proposed sequence of instantonic transitions between saddle points in the extended phase space.

We also note that reaching a ground-state configuration does not require the spin-memory dynamics to reach a fixed point. This is particularly true for optimization problems, like the present one, where spin frustration impedes the satisfaction of all bonds. The attractor of Eqs.~(\ref{eq:spin-memory-dynamics}) and~(\ref{eq:spin-memory-dynamics-1}) is then a quasiperiodic orbit, sketched in Fig.~\ref{fig:collective-spin-dynamics}(b)~\footnote{Our simulations suggest nonchaotic long-time dynamics in the regimes studied, which we interpret as quasiperiodic motion on an attracting torus. Ground-state configurations are reached from all sampled initial conditions, including at larger memory rates where the time to solution scales exponentially with system size [Fig.~\ref{fig:scaling-comparison}(b)]. Such exponential scaling does not, by itself, imply chaotic dynamics.}. In the example shown, the system continues evolving after its first ground-state visit and subsequently visits both symmetry-related ground states (see also the \hyperref[sec:endmatter-occupancy]{End Matter}).

{\it Time to solution (TTS) during ground-state search---}We next study how the number of steps required to first reach a ground state scales with system size. Figure~\ref{fig:scaling-comparison}(a) compares our memcomputing dynamics, PT using an adaptive temperature ladder, SB~\cite{gotoHighperformanceCombinatorialOptimization2021}, and CAC~\cite{leleuDestabilizationLocalMinima2019}. For each method and size, we report the median over 100 instances, with shaded bands indicating the 25th--75th percentiles. For the dynamical solvers, one step corresponds to one integration update. For PT, one step denotes a sweep through all spins of one replica. A complete sweep across the 64 replicas therefore contributes 64 steps. Exchange attempts are performed but are not counted separately. For SB and CAC, we tune the parameters at one system size and use the selected values across all tested sizes, and we count the total number of integration steps across all restart attempts. Implementation details and parameter-tuning procedures for all solvers are provided in the SM~\cite{supplementalMaterial} (Sec.~\ref{sec:sm-numerical-methods}).

From Fig.~\ref{fig:scaling-comparison}(a), it is clear that the median number of integration steps for the memcomputing dynamics follows a power law up to the largest size tested (\(N=5000\)), with a fit proportional to \(N^{1.373\pm0.005}\). The observed power-law scaling is compatible with the instanton picture discussed previously. In contrast, over their respective measured ranges, PT and the Ising machines SB and CAC exhibit exponential scaling. The largest sizes studied were determined by the available computational resources, rather than by an established limit of each method~\footnote{For \(N=5000\), we estimate a median solution time per instance of 13 minutes for our memcomputing implementation on a single NVIDIA RTX PRO 6000 Blackwell Server Edition GPU. Extending the fitted curves in Fig.~\ref{fig:scaling-comparison}(a) to this size and using the measured time per step on the same GPU gives estimated median times of 18,000 years for SB and 1.2 million years for both PT and CAC.}.

Figure~\ref{fig:scaling-comparison}(b) shows that the scaling of our dynamics depends on the rate \(\gamma\) at which the memory varies with respect to the spins. For the four tested values \(\gamma=0.002,\,0.004,\,0.01,\) and \(0.02\), the median number of integration steps follows a power law over the tested sizes, with fitted exponents between 1.35 and 1.37. Smaller values of \(\gamma\) increase the number of steps while leaving the fitted exponents almost unchanged, indicating that their main effect over this range is to change the scaling prefactor. Notably, the power-law scaling occurs over a range of \(\gamma\) values spanning at least one order of magnitude, which implies that precise tuning of the memory-rate parameter \(\gamma\) in Eq.~(\ref{eq:spin-memory-dynamics-1}) is not necessary. 

Rather, increasing $\gamma$ further shows that the memcomputing dynamics transition to an exponential scaling [this is shown in Fig.~\ref{fig:scaling-comparison}(b) for \(\gamma=1\)]. This means that time-scale separation between the spin and memory variables is necessary for efficient ground-state search, as long-range order is destroyed when the memory variables vary too fast compared to the spin variables (see also below). This is consistent with previous memcomputing work~\cite{diventraMemComputingFundamentalsApplications2022, siplingMemoryinducedLongrangeOrder2025a, siplingPhasespaceEngineeringCollective2026}. 

To study the transition from polynomial to exponential scaling, we introduce the following order parameter,
\begin{equation}
m(N,\gamma)=\frac{R_0(N)}{\gamma\,\mu(N,\gamma)},\label{OP}
\end{equation}
with \(R_0(N)=\lim_{\gamma\to0^+}\gamma\mu(N,\gamma)\).
Here, \(\mu(N,\gamma)\) is the mean number of integration steps to first reach a ground state at a given size $N$. At the smallest rates studied, the mean number of steps is approximately proportional to \(1/\gamma\), motivating the extrapolation of \(\gamma\mu\) to \(R_0(N)\). The ratio~(\ref{OP}) then compares the mean number of steps with the small-\(\gamma\) prediction \(R_0(N)/\gamma\). It approaches one as \(\gamma\to0^+\), while values below one indicate that the search requires more steps than this prediction. Figure~\ref{fig:scaling-comparison}(c) shows that \(m\) decreases as \(\gamma\) increases for each size $N$. The decrease becomes sharper for larger systems, with the curves separating most clearly in the crossover region. For \(N=1600\), \(-\mathrm{d}m/\mathrm{d}\ln\gamma\) measures the decrease per logarithmic interval and peaks near \(\gamma=0.034\), identifying where \(m\) decreases most sharply. Together with Fig.~\ref{fig:scaling-comparison}(b), these results suggest a continuous phase transition in the Banach space of functional forms of TTS scaling functions. However, further analysis is needed to determine whether the observed crossover separates two distinct dynamical phases in the large-system limit.

\begin{figure}[t]
\centering
\makebox[\columnwidth][l]{\hspace*{-4mm}\includegraphics[width=\columnwidth]{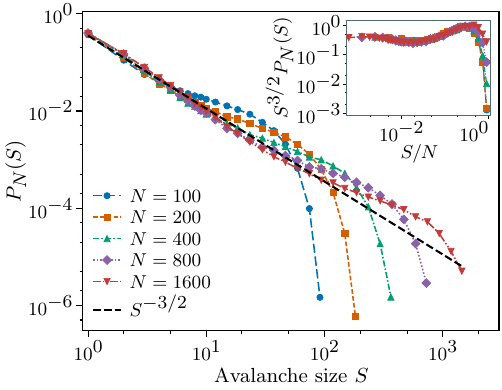}}
\caption{\textbf{Avalanche statistics.} Avalanche-size distributions for the memcomputing dynamics, Eqs.~(\ref{eq:spin-memory-dynamics}) and~(\ref{eq:spin-memory-dynamics-1}), on fully connected Ising spin-glass instances with \(\gamma=0.001\). The size \(S\) counts the distinct spins participating in an avalanche. The black dashed line shows the mean-field power-law reference \(S^{-3/2}\). The inset tests finite-size scaling by plotting \(S^{3/2}P_N(S)\) versus \(S/N\), evaluated at the bin centers. More numerical details are in the SM~\cite{supplementalMaterial}.}
\label{fig:avalanche-statistics}
\end{figure}

{\it Avalanche statistics---}Finally, we confirm that these memcomputing dynamics develop memory-induced long-range correlations among spins. For this, we compute the avalanche-size distributions from bursts of spin flips [cf.\ Fig.~\ref{fig:collective-spin-dynamics}(a)]. An avalanche groups flips of different spins connected by time separations no greater than a prescribed time window, and its size \(S\) counts the distinct participating spins. More details on how these avalanches are determined are reported in the SM~\cite{supplementalMaterial} (Sec.~\ref{sec:sm-avalanche-grouping-method} and Fig.~\ref{fig:sm-avalanche-methods}).

Figure~\ref{fig:avalanche-statistics} shows avalanche-size distributions pooled across instances for \(\gamma=0.001\). They approximately follow the mean-field \(S^{-3/2}\) reference~\cite{zapperiSelfOrganizedBranchingProcesses1995} over an intermediate range, with broad bumps at larger sizes consistent with finite-size effects. For \(N=1600\), a power-law fit \(P_N(S)\propto S^{-\tau}\) over \(1\leq S\leq400\) gives \(\tau=1.517\pm 0.004\). The fitting procedure is described in the SM~\cite{supplementalMaterial} (Sec.~\ref{sec:sm-avalanche-power-law-fit}). To test finite-size scaling~\cite{fisherScalingTheory1972,sethnaCracklingNoise2001}, the inset of Fig.~\ref{fig:avalanche-statistics} plots \(S^{3/2}P_N(S)\) versus \(S/N\), using the mean-field reference exponent \(3/2\). The rescaled distributions show good overlap over an intermediate range, with mild deviations in the tails. The limits of this avalanche analysis at larger \(\gamma\) are discussed in the SM~\cite{supplementalMaterial} (Sec.~\ref{sec:sm-avalanche-separation} and Fig.~\ref{fig:sm-memory-rate-avalanche-separation}).

These observations are consistent with the mean-field critical branching description developed for digital memcomputing machines, which gives an asymptotic avalanche-size distribution proportional to \(S^{-3/2}\)~\cite{beardenCriticalBranchingProcesses2019, diventraMemComputingFundamentalsApplications2022}. They show that memory induces collective spin events across a broad range of sizes, including avalanches involving a large fraction of the spins during ground-state search.

{\it Conclusion---}We have demonstrated that memcomputing machines can find the ground state of fully connected Ising spin-glass instances efficiently. The median number of integration steps follows a power law up to the sizes tested, with fixed parameters across sizes and instances. This is due to the combined effect of collective dynamics between saddle points of the spin-memory phase space, with the saddle points originating from the local minima of the original binary Hamiltonian. Parallel tempering and dynamical Ising machines instead exhibit exponential scaling over their respective measured ranges. The power-law scaling occurs for several values of the rate of change of the memory degrees of freedom, spanning at least one order of magnitude. When the time-scale separation between spins and memories is reduced, an exponential scaling of TTS emerges, with such a transition appearing to be continuous. These observations highlight the importance of the time scales of the two coupled degrees of freedom (fast spins, slow memories) while showing that efficient search does not require precise tuning to a single value of the memory time scale. Together, these results connect memory-induced collective dynamics with efficient ground-state search in a simple model, thus providing a solid starting point for tackling other types of optimization problems 
with equally challenging nonconvex landscapes.

\begin{acknowledgments}
V.D., C.S., and M.D. are supported by NSF Grant No.~ECCS-2229880 and the Center for Memory and Recording Research. 
\end{acknowledgments}

\section*{Author contributions}
M.D. suggested and supervised the work. V.D. developed the software code used to execute the numerical simulations and performed all computations. C.S. performed the theoretical analysis. All authors have read and contributed to the writing of the paper.

\section*{Data, materials, and software availability}

The Python simulation code for data generation is available at \url{https://github.com/valeriandemaurex/dense-ising-dynamics}.

\bibliography{refs,paper-notes}% Produces the bibliography via BibTeX.

\begin{thebibliography}{12}%
\makeatletter
\providecommand \@ifxundefined [1]{%
 \@ifx{#1\undefined}
}%
\providecommand \@ifnum [1]{%
 \ifnum #1\expandafter \@firstoftwo
 \else \expandafter \@secondoftwo
 \fi
}%
\providecommand \@ifx [1]{%
 \ifx #1\expandafter \@firstoftwo
 \else \expandafter \@secondoftwo
 \fi
}%
\providecommand \natexlab [1]{#1}%
\providecommand \enquote  [1]{``#1''}%
\providecommand \bibnamefont  [1]{#1}%
\providecommand \bibfnamefont [1]{#1}%
\providecommand \citenamefont [1]{#1}%
\providecommand \href@noop [0]{\@secondoftwo}%
\providecommand \href [0]{\begingroup \@sanitize@url \@href}%
\providecommand \@href[1]{\@@startlink{#1}\@@href}%
\providecommand \@@href[1]{\endgroup#1\@@endlink}%
\providecommand \@sanitize@url [0]{\catcode `\\12\catcode `\$12\catcode
  `\&12\catcode `\#12\catcode `\^12\catcode `\_12\catcode `\%12\relax}%
\providecommand \@@startlink[1]{}%
\providecommand \@@endlink[0]{}%
\providecommand \url  [0]{\begingroup\@sanitize@url \@url }%
\providecommand \@url [1]{\endgroup\@href {#1}{\urlprefix }}%
\providecommand \urlprefix  [0]{URL }%
\providecommand \Eprint [0]{\href }%
\providecommand \doibase [0]{https://doi.org/}%
\providecommand \selectlanguage [0]{\@gobble}%
\providecommand \bibinfo  [0]{\@secondoftwo}%
\providecommand \bibfield  [0]{\@secondoftwo}%
\providecommand \translation [1]{[#1]}%
\providecommand \BibitemOpen [0]{}%
\providecommand \bibitemStop [0]{}%
\providecommand \bibitemNoStop [0]{.\EOS\space}%
\providecommand \EOS [0]{\spacefactor3000\relax}%
\providecommand \BibitemShut  [1]{\csname bibitem#1\endcsname}%
\let\auto@bib@innerbib\@empty
%</preamble>
\bibitem [{\citenamefont {Hukushima}\ and\ \citenamefont
  {Nemoto}(1996)}]{hukushimaExchangeMonteCarlo1996}%
  \BibitemOpen
  \bibfield  {author} {\bibinfo {author} {\bibfnamefont {K.}~\bibnamefont
  {Hukushima}}\ and\ \bibinfo {author} {\bibfnamefont {K.}~\bibnamefont
  {Nemoto}},\ }\href {https://doi.org/10.1143/JPSJ.65.1604} {\bibfield
  {journal} {\bibinfo  {journal} {Journal of the Physical Society of Japan}\
  }\textbf {\bibinfo {volume} {65}},\ \bibinfo {pages} {1604} (\bibinfo {year}
  {1996})}\BibitemShut {NoStop}%
\bibitem [{\citenamefont {Houdayer}(2001)}]{houdayer2001cluster}%
  \BibitemOpen
  \bibfield  {author} {\bibinfo {author} {\bibfnamefont {J.}~\bibnamefont
  {Houdayer}},\ }\href {https://doi.org/10.1007/PL00011151} {\bibfield
  {journal} {\bibinfo  {journal} {The European Physical Journal B-Condensed
  Matter and Complex Systems}\ }\textbf {\bibinfo {volume} {22}},\ \bibinfo
  {pages} {479} (\bibinfo {year} {2001})}\BibitemShut {NoStop}%
\bibitem [{\citenamefont {Zhu}\ \emph {et~al.}(2015)\citenamefont {Zhu},
  \citenamefont {Ochoa},\ and\ \citenamefont
  {Katzgraber}}]{zhuEfficientClusterAlgorithm2015}%
  \BibitemOpen
  \bibfield  {author} {\bibinfo {author} {\bibfnamefont {Z.}~\bibnamefont
  {Zhu}}, \bibinfo {author} {\bibfnamefont {A.~J.}\ \bibnamefont {Ochoa}},\
  and\ \bibinfo {author} {\bibfnamefont {H.~G.}\ \bibnamefont {Katzgraber}},\
  }\href {https://doi.org/10.1103/PhysRevLett.115.077201} {\bibfield  {journal}
  {\bibinfo  {journal} {Physical Review Letters}\ }\textbf {\bibinfo {volume}
  {115}},\ \bibinfo {pages} {077201} (\bibinfo {year} {2015})}\BibitemShut
  {NoStop}%
\bibitem [{\citenamefont {Katzgraber}\ \emph {et~al.}(2006)\citenamefont
  {Katzgraber}, \citenamefont {Trebst}, \citenamefont {Huse},\ and\
  \citenamefont {Troyer}}]{katzgraberFeedbackoptimizedParallelTempering2006}%
  \BibitemOpen
  \bibfield  {author} {\bibinfo {author} {\bibfnamefont {H.~G.}\ \bibnamefont
  {Katzgraber}}, \bibinfo {author} {\bibfnamefont {S.}~\bibnamefont {Trebst}},
  \bibinfo {author} {\bibfnamefont {D.~A.}\ \bibnamefont {Huse}},\ and\
  \bibinfo {author} {\bibfnamefont {M.}~\bibnamefont {Troyer}},\ }\href
  {https://doi.org/10.1088/1742-5468/2006/03/P03018} {\bibfield  {journal}
  {\bibinfo  {journal} {Journal of Statistical Mechanics: Theory and
  Experiment}\ }\textbf {\bibinfo {volume} {2006}},\ \bibinfo {pages} {P03018}
  (\bibinfo {year} {2006})}\BibitemShut {NoStop}%
\bibitem [{\citenamefont {Rozada}\ \emph {et~al.}(2019)\citenamefont {Rozada},
  \citenamefont {Aramon}, \citenamefont {Machta},\ and\ \citenamefont
  {Katzgraber}}]{rozadaEffectsSettingTemperatures2019}%
  \BibitemOpen
  \bibfield  {author} {\bibinfo {author} {\bibfnamefont {I.}~\bibnamefont
  {Rozada}}, \bibinfo {author} {\bibfnamefont {M.}~\bibnamefont {Aramon}},
  \bibinfo {author} {\bibfnamefont {J.}~\bibnamefont {Machta}},\ and\ \bibinfo
  {author} {\bibfnamefont {H.~G.}\ \bibnamefont {Katzgraber}},\ }\href
  {https://doi.org/10.1103/PhysRevE.100.043311} {\bibfield  {journal} {\bibinfo
   {journal} {Physical Review E}\ }\textbf {\bibinfo {volume} {100}},\ \bibinfo
  {pages} {043311} (\bibinfo {year} {2019})}\BibitemShut {NoStop}%
\bibitem [{\citenamefont {Goto}\ \emph {et~al.}(2021)\citenamefont {Goto},
  \citenamefont {Endo}, \citenamefont {Suzuki}, \citenamefont {Sakai},
  \citenamefont {Kanao}, \citenamefont {Hamakawa}, \citenamefont {Hidaka},
  \citenamefont {Yamasaki},\ and\ \citenamefont
  {Tatsumura}}]{gotoHighperformanceCombinatorialOptimization2021}%
  \BibitemOpen
  \bibfield  {author} {\bibinfo {author} {\bibfnamefont {H.}~\bibnamefont
  {Goto}}, \bibinfo {author} {\bibfnamefont {K.}~\bibnamefont {Endo}}, \bibinfo
  {author} {\bibfnamefont {M.}~\bibnamefont {Suzuki}}, \bibinfo {author}
  {\bibfnamefont {Y.}~\bibnamefont {Sakai}}, \bibinfo {author} {\bibfnamefont
  {T.}~\bibnamefont {Kanao}}, \bibinfo {author} {\bibfnamefont
  {Y.}~\bibnamefont {Hamakawa}}, \bibinfo {author} {\bibfnamefont
  {R.}~\bibnamefont {Hidaka}}, \bibinfo {author} {\bibfnamefont
  {M.}~\bibnamefont {Yamasaki}},\ and\ \bibinfo {author} {\bibfnamefont
  {K.}~\bibnamefont {Tatsumura}},\ }\href
  {https://doi.org/10.1126/sciadv.abe7953} {\bibfield  {journal} {\bibinfo
  {journal} {Science Advances}\ }\textbf {\bibinfo {volume} {7}},\ \bibinfo
  {pages} {eabe7953} (\bibinfo {year} {2021})}\BibitemShut {NoStop}%
\bibitem [{\citenamefont {Akiba}\ \emph {et~al.}(2019)\citenamefont {Akiba},
  \citenamefont {Sano}, \citenamefont {Yanase}, \citenamefont {Ohta},\ and\
  \citenamefont {Koyama}}]{akibaOptunaNextgenerationHyperparameter2019}%
  \BibitemOpen
  \bibfield  {author} {\bibinfo {author} {\bibfnamefont {T.}~\bibnamefont
  {Akiba}}, \bibinfo {author} {\bibfnamefont {S.}~\bibnamefont {Sano}},
  \bibinfo {author} {\bibfnamefont {T.}~\bibnamefont {Yanase}}, \bibinfo
  {author} {\bibfnamefont {T.}~\bibnamefont {Ohta}},\ and\ \bibinfo {author}
  {\bibfnamefont {M.}~\bibnamefont {Koyama}},\ }in\ \href
  {https://doi.org/10.1145/3292500.3330701} {\emph {\bibinfo {booktitle}
  {Proceedings of the 25th ACM SIGKDD International Conference on Knowledge
  Discovery \& Data Mining}}}\ (\bibinfo  {publisher} {Association for
  Computing Machinery},\ \bibinfo {year} {2019})\ pp.\ \bibinfo {pages}
  {2623--2631}\BibitemShut {NoStop}%
\bibitem [{\citenamefont {Leleu}\ \emph {et~al.}(2019)\citenamefont {Leleu},
  \citenamefont {Yamamoto}, \citenamefont {McMahon},\ and\ \citenamefont
  {Aihara}}]{leleuDestabilizationLocalMinima2019}%
  \BibitemOpen
  \bibfield  {author} {\bibinfo {author} {\bibfnamefont {T.}~\bibnamefont
  {Leleu}}, \bibinfo {author} {\bibfnamefont {Y.}~\bibnamefont {Yamamoto}},
  \bibinfo {author} {\bibfnamefont {P.~L.}\ \bibnamefont {McMahon}},\ and\
  \bibinfo {author} {\bibfnamefont {K.}~\bibnamefont {Aihara}},\ }\href
  {https://doi.org/10.1103/PhysRevLett.122.040607} {\bibfield  {journal}
  {\bibinfo  {journal} {Physical Review Letters}\ }\textbf {\bibinfo {volume}
  {122}},\ \bibinfo {pages} {040607} (\bibinfo {year} {2019})}\BibitemShut
  {NoStop}%
\bibitem [{\citenamefont {Efron}(1979)}]{efronBootstrapMethodsAnother1979}%
  \BibitemOpen
  \bibfield  {author} {\bibinfo {author} {\bibfnamefont {B.}~\bibnamefont
  {Efron}},\ }\href {https://doi.org/10.1214/aos/1176344552} {\bibfield
  {journal} {\bibinfo  {journal} {The Annals of Statistics}\ }\textbf {\bibinfo
  {volume} {7}},\ \bibinfo {pages} {1} (\bibinfo {year} {1979})}\BibitemShut
  {NoStop}%
\bibitem [{\citenamefont {Hamze}\ \emph {et~al.}(2020)\citenamefont {Hamze},
  \citenamefont {Raymond}, \citenamefont {Pattison}, \citenamefont {Biswas},\
  and\ \citenamefont {Katzgraber}}]{hamzeWishartPlantedEnsemble2020}%
  \BibitemOpen
  \bibfield  {author} {\bibinfo {author} {\bibfnamefont {F.}~\bibnamefont
  {Hamze}}, \bibinfo {author} {\bibfnamefont {J.}~\bibnamefont {Raymond}},
  \bibinfo {author} {\bibfnamefont {C.~A.}\ \bibnamefont {Pattison}}, \bibinfo
  {author} {\bibfnamefont {K.}~\bibnamefont {Biswas}},\ and\ \bibinfo {author}
  {\bibfnamefont {H.~G.}\ \bibnamefont {Katzgraber}},\ }\href
  {https://doi.org/10.1103/PhysRevE.101.052102} {\bibfield  {journal} {\bibinfo
   {journal} {Physical Review E}\ }\textbf {\bibinfo {volume} {101}},\ \bibinfo
  {pages} {052102} (\bibinfo {year} {2020})}\BibitemShut {NoStop}%
\bibitem [{\citenamefont {Di~Ventra}\ and\ \citenamefont
  {Ovchinnikov}(2019)}]{diventraDigitalMemcomputingLogic2019}%
  \BibitemOpen
  \bibfield  {author} {\bibinfo {author} {\bibfnamefont {M.}~\bibnamefont
  {Di~Ventra}}\ and\ \bibinfo {author} {\bibfnamefont {I.~V.}\ \bibnamefont
  {Ovchinnikov}},\ }\href {https://doi.org/10.1016/j.aop.2019.167935}
  {\bibfield  {journal} {\bibinfo  {journal} {Annals of Physics}\ }\textbf
  {\bibinfo {volume} {409}},\ \bibinfo {pages} {167935} (\bibinfo {year}
  {2019})}\BibitemShut {NoStop}%
\bibitem [{\citenamefont
  {Di~Ventra}(2022)}]{diventraMemComputingFundamentalsApplications2022}%
  \BibitemOpen
  \bibfield  {author} {\bibinfo {author} {\bibfnamefont {M.}~\bibnamefont
  {Di~Ventra}},\ }\href {https://doi.org/10.1093/oso/9780192845320.001.0001}
  {\emph {\bibinfo {title} {{{MemComputing}}: {{Fundamentals}} and
  {{Applications}}}}},\ \bibinfo {edition} {1st}\ ed.\ (\bibinfo  {publisher}
  {Oxford University Press},\ \bibinfo {year} {2022})\BibitemShut {NoStop}%
\end{thebibliography}%


\begin{thebibliography}{48}%
\makeatletter
\providecommand \@ifxundefined [1]{%
 \@ifx{#1\undefined}
}%
\providecommand \@ifnum [1]{%
 \ifnum #1\expandafter \@firstoftwo
 \else \expandafter \@secondoftwo
 \fi
}%
\providecommand \@ifx [1]{%
 \ifx #1\expandafter \@firstoftwo
 \else \expandafter \@secondoftwo
 \fi
}%
\providecommand \natexlab [1]{#1}%
\providecommand \enquote  [1]{``#1''}%
\providecommand \bibnamefont  [1]{#1}%
\providecommand \bibfnamefont [1]{#1}%
\providecommand \citenamefont [1]{#1}%
\providecommand \href@noop [0]{\@secondoftwo}%
\providecommand \href [0]{\begingroup \@sanitize@url \@href}%
\providecommand \@href[1]{\@@startlink{#1}\@@href}%
\providecommand \@@href[1]{\endgroup#1\@@endlink}%
\providecommand \@sanitize@url [0]{\catcode `\\12\catcode `\$12\catcode
  `\&12\catcode `\#12\catcode `\^12\catcode `\_12\catcode `\%12\relax}%
\providecommand \@@startlink[1]{}%
\providecommand \@@endlink[0]{}%
\providecommand \url  [0]{\begingroup\@sanitize@url \@url }%
\providecommand \@url [1]{\endgroup\@href {#1}{\urlprefix }}%
\providecommand \urlprefix  [0]{URL }%
\providecommand \Eprint [0]{\href }%
\providecommand \doibase [0]{https://doi.org/}%
\providecommand \selectlanguage [0]{\@gobble}%
\providecommand \bibinfo  [0]{\@secondoftwo}%
\providecommand \bibfield  [0]{\@secondoftwo}%
\providecommand \translation [1]{[#1]}%
\providecommand \BibitemOpen [0]{}%
\providecommand \bibitemStop [0]{}%
\providecommand \bibitemNoStop [0]{.\EOS\space}%
\providecommand \EOS [0]{\spacefactor3000\relax}%
\providecommand \BibitemShut  [1]{\csname bibitem#1\endcsname}%
\let\auto@bib@innerbib\@empty
%</preamble>
\bibitem [{\citenamefont
  {Barahona}(1982)}]{barahonaComputationalComplexityIsing1982}%
  \BibitemOpen
  \bibfield  {author} {\bibinfo {author} {\bibfnamefont {F.}~\bibnamefont
  {Barahona}},\ }\href {https://doi.org/10.1088/0305-4470/15/10/028} {\bibfield
   {journal} {\bibinfo  {journal} {Journal of Physics A: Mathematical and
  General}\ }\textbf {\bibinfo {volume} {15}},\ \bibinfo {pages} {3241}
  (\bibinfo {year} {1982})}\BibitemShut {NoStop}%
\bibitem [{\citenamefont {Lucas}(2014)}]{lucasIsingFormulationsMany2014}%
  \BibitemOpen
  \bibfield  {author} {\bibinfo {author} {\bibfnamefont {A.}~\bibnamefont
  {Lucas}},\ }\href {https://doi.org/10.3389/fphy.2014.00005} {\bibfield
  {journal} {\bibinfo  {journal} {Frontiers in Physics}\ }\textbf {\bibinfo
  {volume} {2}},\ \bibinfo {pages} {5} (\bibinfo {year} {2014})}\BibitemShut
  {NoStop}%
\bibitem [{\citenamefont {Binder}\ and\ \citenamefont
  {Young}(1986)}]{binderSpinGlassesExperimental1986}%
  \BibitemOpen
  \bibfield  {author} {\bibinfo {author} {\bibfnamefont {K.}~\bibnamefont
  {Binder}}\ and\ \bibinfo {author} {\bibfnamefont {A.~P.}\ \bibnamefont
  {Young}},\ }\href {https://doi.org/10.1103/RevModPhys.58.801} {\bibfield
  {journal} {\bibinfo  {journal} {Reviews of Modern Physics}\ }\textbf
  {\bibinfo {volume} {58}},\ \bibinfo {pages} {801} (\bibinfo {year}
  {1986})}\BibitemShut {NoStop}%
\bibitem [{\citenamefont {Bellitti}\ \emph {et~al.}(2021)\citenamefont
  {Bellitti}, \citenamefont {{Ricci-Tersenghi}},\ and\ \citenamefont
  {Scardicchio}}]{bellittiEntropicBarriersReason2021}%
  \BibitemOpen
  \bibfield  {author} {\bibinfo {author} {\bibfnamefont {M.}~\bibnamefont
  {Bellitti}}, \bibinfo {author} {\bibfnamefont {F.}~\bibnamefont
  {{Ricci-Tersenghi}}},\ and\ \bibinfo {author} {\bibfnamefont
  {A.}~\bibnamefont {Scardicchio}},\ }\href
  {https://doi.org/10.1103/PhysRevResearch.3.043015} {\bibfield  {journal}
  {\bibinfo  {journal} {Physical Review Research}\ }\textbf {\bibinfo {volume}
  {3}},\ \bibinfo {pages} {043015} (\bibinfo {year} {2021})}\BibitemShut
  {NoStop}%
\bibitem [{\citenamefont {Kirkpatrick}\ \emph {et~al.}(1983)\citenamefont
  {Kirkpatrick}, \citenamefont {Gelatt},\ and\ \citenamefont
  {Vecchi}}]{kirkpatrickOptimizationSimulatedAnnealing1983}%
  \BibitemOpen
  \bibfield  {author} {\bibinfo {author} {\bibfnamefont {S.}~\bibnamefont
  {Kirkpatrick}}, \bibinfo {author} {\bibfnamefont {C.~D.}\ \bibnamefont
  {Gelatt}},\ and\ \bibinfo {author} {\bibfnamefont {M.~P.}\ \bibnamefont
  {Vecchi}},\ }\href {https://doi.org/10.1126/science.220.4598.671} {\bibfield
  {journal} {\bibinfo  {journal} {Science}\ }\textbf {\bibinfo {volume}
  {220}},\ \bibinfo {pages} {671} (\bibinfo {year} {1983})}\BibitemShut
  {NoStop}%
\bibitem [{\citenamefont {Hukushima}\ and\ \citenamefont
  {Nemoto}(1996)}]{hukushimaExchangeMonteCarlo1996}%
  \BibitemOpen
  \bibfield  {author} {\bibinfo {author} {\bibfnamefont {K.}~\bibnamefont
  {Hukushima}}\ and\ \bibinfo {author} {\bibfnamefont {K.}~\bibnamefont
  {Nemoto}},\ }\href {https://doi.org/10.1143/JPSJ.65.1604} {\bibfield
  {journal} {\bibinfo  {journal} {Journal of the Physical Society of Japan}\
  }\textbf {\bibinfo {volume} {65}},\ \bibinfo {pages} {1604} (\bibinfo {year}
  {1996})}\BibitemShut {NoStop}%
\bibitem [{\citenamefont {McMahon}\ \emph {et~al.}(2016)\citenamefont
  {McMahon}, \citenamefont {Marandi}, \citenamefont {Haribara}, \citenamefont
  {Hamerly}, \citenamefont {Langrock}, \citenamefont {Tamate}, \citenamefont
  {Inagaki}, \citenamefont {Takesue}, \citenamefont {Utsunomiya}, \citenamefont
  {Aihara}, \citenamefont {Byer}, \citenamefont {Fejer}, \citenamefont
  {Mabuchi},\ and\ \citenamefont
  {Yamamoto}}]{mcmahonFullyProgrammable100spin2016}%
  \BibitemOpen
  \bibfield  {author} {\bibinfo {author} {\bibfnamefont {P.~L.}\ \bibnamefont
  {McMahon}}, \bibinfo {author} {\bibfnamefont {A.}~\bibnamefont {Marandi}},
  \bibinfo {author} {\bibfnamefont {Y.}~\bibnamefont {Haribara}}, \bibinfo
  {author} {\bibfnamefont {R.}~\bibnamefont {Hamerly}}, \bibinfo {author}
  {\bibfnamefont {C.}~\bibnamefont {Langrock}}, \bibinfo {author}
  {\bibfnamefont {S.}~\bibnamefont {Tamate}}, \bibinfo {author} {\bibfnamefont
  {T.}~\bibnamefont {Inagaki}}, \bibinfo {author} {\bibfnamefont
  {H.}~\bibnamefont {Takesue}}, \bibinfo {author} {\bibfnamefont
  {S.}~\bibnamefont {Utsunomiya}}, \bibinfo {author} {\bibfnamefont
  {K.}~\bibnamefont {Aihara}}, \bibinfo {author} {\bibfnamefont {R.~L.}\
  \bibnamefont {Byer}}, \bibinfo {author} {\bibfnamefont {M.~M.}\ \bibnamefont
  {Fejer}}, \bibinfo {author} {\bibfnamefont {H.}~\bibnamefont {Mabuchi}},\
  and\ \bibinfo {author} {\bibfnamefont {Y.}~\bibnamefont {Yamamoto}},\ }\href
  {https://doi.org/10.1126/science.aah5178} {\bibfield  {journal} {\bibinfo
  {journal} {Science}\ }\textbf {\bibinfo {volume} {354}},\ \bibinfo {pages}
  {614} (\bibinfo {year} {2016})}\BibitemShut {NoStop}%
\bibitem [{\citenamefont {Mohseni}\ \emph {et~al.}(2022)\citenamefont
  {Mohseni}, \citenamefont {McMahon},\ and\ \citenamefont
  {Byrnes}}]{mohseniIsingMachinesHardware2022}%
  \BibitemOpen
  \bibfield  {author} {\bibinfo {author} {\bibfnamefont {N.}~\bibnamefont
  {Mohseni}}, \bibinfo {author} {\bibfnamefont {P.~L.}\ \bibnamefont
  {McMahon}},\ and\ \bibinfo {author} {\bibfnamefont {T.}~\bibnamefont
  {Byrnes}},\ }\href {https://doi.org/10.1038/s42254-022-00440-8} {\bibfield
  {journal} {\bibinfo  {journal} {Nature Reviews Physics}\ }\textbf {\bibinfo
  {volume} {4}},\ \bibinfo {pages} {363} (\bibinfo {year} {2022})}\BibitemShut
  {NoStop}%
\bibitem [{\citenamefont {Hopfield}\ and\ \citenamefont
  {Tank}(1986)}]{hopfieldComputingNeuralCircuits1986}%
  \BibitemOpen
  \bibfield  {author} {\bibinfo {author} {\bibfnamefont {J.~J.}\ \bibnamefont
  {Hopfield}}\ and\ \bibinfo {author} {\bibfnamefont {D.~W.}\ \bibnamefont
  {Tank}},\ }\href {https://doi.org/10.1126/science.3755256} {\bibfield
  {journal} {\bibinfo  {journal} {Science}\ }\textbf {\bibinfo {volume}
  {233}},\ \bibinfo {pages} {625} (\bibinfo {year} {1986})}\BibitemShut
  {NoStop}%
\bibitem [{\citenamefont {Wang}\ \emph {et~al.}(2021)\citenamefont {Wang},
  \citenamefont {Wu}, \citenamefont {Nobel},\ and\ \citenamefont
  {Roychowdhury}}]{wangSolvingCombinatorialOptimisation2021}%
  \BibitemOpen
  \bibfield  {author} {\bibinfo {author} {\bibfnamefont {T.}~\bibnamefont
  {Wang}}, \bibinfo {author} {\bibfnamefont {L.}~\bibnamefont {Wu}}, \bibinfo
  {author} {\bibfnamefont {P.}~\bibnamefont {Nobel}},\ and\ \bibinfo {author}
  {\bibfnamefont {J.}~\bibnamefont {Roychowdhury}},\ }\href
  {https://doi.org/10.1007/s11047-021-09845-3} {\bibfield  {journal} {\bibinfo
  {journal} {Natural Computing}\ }\textbf {\bibinfo {volume} {20}},\ \bibinfo
  {pages} {287} (\bibinfo {year} {2021})}\BibitemShut {NoStop}%
\bibitem [{\citenamefont {Kalinin}\ and\ \citenamefont
  {Berloff}(2018)}]{kalininGlobalOptimizationSpin2018}%
  \BibitemOpen
  \bibfield  {author} {\bibinfo {author} {\bibfnamefont {K.~P.}\ \bibnamefont
  {Kalinin}}\ and\ \bibinfo {author} {\bibfnamefont {N.~G.}\ \bibnamefont
  {Berloff}},\ }\href {https://doi.org/10.1038/s41598-018-35416-1} {\bibfield
  {journal} {\bibinfo  {journal} {Scientific Reports}\ }\textbf {\bibinfo
  {volume} {8}},\ \bibinfo {pages} {17791} (\bibinfo {year}
  {2018})}\BibitemShut {NoStop}%
\bibitem [{\citenamefont {Goto}\ \emph {et~al.}(2019)\citenamefont {Goto},
  \citenamefont {Tatsumura},\ and\ \citenamefont
  {Dixon}}]{gotoCombinatorialOptimizationSimulating2019}%
  \BibitemOpen
  \bibfield  {author} {\bibinfo {author} {\bibfnamefont {H.}~\bibnamefont
  {Goto}}, \bibinfo {author} {\bibfnamefont {K.}~\bibnamefont {Tatsumura}},\
  and\ \bibinfo {author} {\bibfnamefont {A.~R.}\ \bibnamefont {Dixon}},\ }\href
  {https://doi.org/10.1126/sciadv.aav2372} {\bibfield  {journal} {\bibinfo
  {journal} {Science Advances}\ }\textbf {\bibinfo {volume} {5}},\ \bibinfo
  {pages} {eaav2372} (\bibinfo {year} {2019})}\BibitemShut {NoStop}%
\bibitem [{\citenamefont {Goto}\ \emph {et~al.}(2021)\citenamefont {Goto},
  \citenamefont {Endo}, \citenamefont {Suzuki}, \citenamefont {Sakai},
  \citenamefont {Kanao}, \citenamefont {Hamakawa}, \citenamefont {Hidaka},
  \citenamefont {Yamasaki},\ and\ \citenamefont
  {Tatsumura}}]{gotoHighperformanceCombinatorialOptimization2021}%
  \BibitemOpen
  \bibfield  {author} {\bibinfo {author} {\bibfnamefont {H.}~\bibnamefont
  {Goto}}, \bibinfo {author} {\bibfnamefont {K.}~\bibnamefont {Endo}}, \bibinfo
  {author} {\bibfnamefont {M.}~\bibnamefont {Suzuki}}, \bibinfo {author}
  {\bibfnamefont {Y.}~\bibnamefont {Sakai}}, \bibinfo {author} {\bibfnamefont
  {T.}~\bibnamefont {Kanao}}, \bibinfo {author} {\bibfnamefont
  {Y.}~\bibnamefont {Hamakawa}}, \bibinfo {author} {\bibfnamefont
  {R.}~\bibnamefont {Hidaka}}, \bibinfo {author} {\bibfnamefont
  {M.}~\bibnamefont {Yamasaki}},\ and\ \bibinfo {author} {\bibfnamefont
  {K.}~\bibnamefont {Tatsumura}},\ }\href
  {https://doi.org/10.1126/sciadv.abe7953} {\bibfield  {journal} {\bibinfo
  {journal} {Science Advances}\ }\textbf {\bibinfo {volume} {7}},\ \bibinfo
  {pages} {eabe7953} (\bibinfo {year} {2021})}\BibitemShut {NoStop}%
\bibitem [{\citenamefont {Leleu}\ \emph {et~al.}(2019)\citenamefont {Leleu},
  \citenamefont {Yamamoto}, \citenamefont {McMahon},\ and\ \citenamefont
  {Aihara}}]{leleuDestabilizationLocalMinima2019}%
  \BibitemOpen
  \bibfield  {author} {\bibinfo {author} {\bibfnamefont {T.}~\bibnamefont
  {Leleu}}, \bibinfo {author} {\bibfnamefont {Y.}~\bibnamefont {Yamamoto}},
  \bibinfo {author} {\bibfnamefont {P.~L.}\ \bibnamefont {McMahon}},\ and\
  \bibinfo {author} {\bibfnamefont {K.}~\bibnamefont {Aihara}},\ }\href
  {https://doi.org/10.1103/PhysRevLett.122.040607} {\bibfield  {journal}
  {\bibinfo  {journal} {Physical Review Letters}\ }\textbf {\bibinfo {volume}
  {122}},\ \bibinfo {pages} {040607} (\bibinfo {year} {2019})}\BibitemShut
  {NoStop}%
\bibitem [{\citenamefont {Leleu}\ \emph {et~al.}(2021)\citenamefont {Leleu},
  \citenamefont {Khoyratee}, \citenamefont {Levi}, \citenamefont {Hamerly},
  \citenamefont {Kohno},\ and\ \citenamefont
  {Aihara}}]{leleuScalingAdvantageChaotic2021}%
  \BibitemOpen
  \bibfield  {author} {\bibinfo {author} {\bibfnamefont {T.}~\bibnamefont
  {Leleu}}, \bibinfo {author} {\bibfnamefont {F.}~\bibnamefont {Khoyratee}},
  \bibinfo {author} {\bibfnamefont {T.}~\bibnamefont {Levi}}, \bibinfo {author}
  {\bibfnamefont {R.}~\bibnamefont {Hamerly}}, \bibinfo {author} {\bibfnamefont
  {T.}~\bibnamefont {Kohno}},\ and\ \bibinfo {author} {\bibfnamefont
  {K.}~\bibnamefont {Aihara}},\ }\href
  {https://doi.org/10.1038/s42005-021-00768-0} {\bibfield  {journal} {\bibinfo
  {journal} {Communications Physics}\ }\textbf {\bibinfo {volume} {4}},\
  \bibinfo {pages} {266} (\bibinfo {year} {2021})}\BibitemShut {NoStop}%
\bibitem [{Note1()}]{Note1}%
  \BibitemOpen
  \bibinfo {note} {The CAC solver used here shares the cubic spin dynamics of a
  standard coherent Ising machine model and adds one feedback variable per
  spin. See Ghimenti {\protect \it et~al.}~\cite
  {ghimentiGeometryDynamicsAnnealed2026} for a study of coherent Ising machines
  on the same spin glass instances of the present work.}\BibitemShut {Stop}%
\bibitem [{\citenamefont
  {Di~Ventra}(2022)}]{diventraMemComputingFundamentalsApplications2022}%
  \BibitemOpen
  \bibfield  {author} {\bibinfo {author} {\bibfnamefont {M.}~\bibnamefont
  {Di~Ventra}},\ }\href {https://doi.org/10.1093/oso/9780192845320.001.0001}
  {\emph {\bibinfo {title} {{{MemComputing}}: {{Fundamentals}} and
  {{Applications}}}}},\ \bibinfo {edition} {1st}\ ed.\ (\bibinfo  {publisher}
  {Oxford University Press},\ \bibinfo {year} {2022})\BibitemShut {NoStop}%
\bibitem [{\citenamefont {Sipling}\ \emph {et~al.}(2025)\citenamefont
  {Sipling}, \citenamefont {Zhang},\ and\ \citenamefont
  {Di~Ventra}}]{siplingMemoryinducedLongrangeOrder2025a}%
  \BibitemOpen
  \bibfield  {author} {\bibinfo {author} {\bibfnamefont {C.}~\bibnamefont
  {Sipling}}, \bibinfo {author} {\bibfnamefont {Y.-H.}\ \bibnamefont {Zhang}},\
  and\ \bibinfo {author} {\bibfnamefont {M.}~\bibnamefont {Di~Ventra}},\ }\href
  {https://doi.org/10.1103/vwk9-79f7} {\bibfield  {journal} {\bibinfo
  {journal} {Physical Review E}\ }\textbf {\bibinfo {volume} {112}},\ \bibinfo
  {pages} {014124} (\bibinfo {year} {2025})}\BibitemShut {NoStop}%
\bibitem [{\citenamefont {Hamerly}\ \emph {et~al.}(2019)\citenamefont
  {Hamerly}, \citenamefont {Inagaki}, \citenamefont {McMahon}, \citenamefont
  {Venturelli}, \citenamefont {Marandi}, \citenamefont {Onodera}, \citenamefont
  {Ng}, \citenamefont {Langrock}, \citenamefont {Inaba}, \citenamefont {Honjo},
  \citenamefont {Enbutsu}, \citenamefont {Umeki}, \citenamefont {Kasahara},
  \citenamefont {Utsunomiya}, \citenamefont {Kako}, \citenamefont
  {Kawarabayashi}, \citenamefont {Byer}, \citenamefont {Fejer}, \citenamefont
  {Mabuchi}, \citenamefont {Englund}, \citenamefont {Rieffel}, \citenamefont
  {Takesue},\ and\ \citenamefont
  {Yamamoto}}]{hamerlyExperimentalInvestigationPerformance2019a}%
  \BibitemOpen
  \bibfield  {author} {\bibinfo {author} {\bibfnamefont {R.}~\bibnamefont
  {Hamerly}}, \bibinfo {author} {\bibfnamefont {T.}~\bibnamefont {Inagaki}},
  \bibinfo {author} {\bibfnamefont {P.~L.}\ \bibnamefont {McMahon}}, \bibinfo
  {author} {\bibfnamefont {D.}~\bibnamefont {Venturelli}}, \bibinfo {author}
  {\bibfnamefont {A.}~\bibnamefont {Marandi}}, \bibinfo {author} {\bibfnamefont
  {T.}~\bibnamefont {Onodera}}, \bibinfo {author} {\bibfnamefont
  {E.}~\bibnamefont {Ng}}, \bibinfo {author} {\bibfnamefont {C.}~\bibnamefont
  {Langrock}}, \bibinfo {author} {\bibfnamefont {K.}~\bibnamefont {Inaba}},
  \bibinfo {author} {\bibfnamefont {T.}~\bibnamefont {Honjo}}, \bibinfo
  {author} {\bibfnamefont {K.}~\bibnamefont {Enbutsu}}, \bibinfo {author}
  {\bibfnamefont {T.}~\bibnamefont {Umeki}}, \bibinfo {author} {\bibfnamefont
  {R.}~\bibnamefont {Kasahara}}, \bibinfo {author} {\bibfnamefont
  {S.}~\bibnamefont {Utsunomiya}}, \bibinfo {author} {\bibfnamefont
  {S.}~\bibnamefont {Kako}}, \bibinfo {author} {\bibfnamefont {K.-i.}\
  \bibnamefont {Kawarabayashi}}, \bibinfo {author} {\bibfnamefont {R.~L.}\
  \bibnamefont {Byer}}, \bibinfo {author} {\bibfnamefont {M.~M.}\ \bibnamefont
  {Fejer}}, \bibinfo {author} {\bibfnamefont {H.}~\bibnamefont {Mabuchi}},
  \bibinfo {author} {\bibfnamefont {D.}~\bibnamefont {Englund}}, \bibinfo
  {author} {\bibfnamefont {E.}~\bibnamefont {Rieffel}}, \bibinfo {author}
  {\bibfnamefont {H.}~\bibnamefont {Takesue}},\ and\ \bibinfo {author}
  {\bibfnamefont {Y.}~\bibnamefont {Yamamoto}},\ }\href
  {https://doi.org/10.1126/sciadv.aau0823} {\bibfield  {journal} {\bibinfo
  {journal} {Science Advances}\ }\textbf {\bibinfo {volume} {5}},\ \bibinfo
  {pages} {eaau0823} (\bibinfo {year} {2019})}\BibitemShut {NoStop}%
\bibitem [{\citenamefont {Hamze}\ \emph {et~al.}(2020)\citenamefont {Hamze},
  \citenamefont {Raymond}, \citenamefont {Pattison}, \citenamefont {Biswas},\
  and\ \citenamefont {Katzgraber}}]{hamzeWishartPlantedEnsemble2020}%
  \BibitemOpen
  \bibfield  {author} {\bibinfo {author} {\bibfnamefont {F.}~\bibnamefont
  {Hamze}}, \bibinfo {author} {\bibfnamefont {J.}~\bibnamefont {Raymond}},
  \bibinfo {author} {\bibfnamefont {C.~A.}\ \bibnamefont {Pattison}}, \bibinfo
  {author} {\bibfnamefont {K.}~\bibnamefont {Biswas}},\ and\ \bibinfo {author}
  {\bibfnamefont {H.~G.}\ \bibnamefont {Katzgraber}},\ }\href
  {https://doi.org/10.1103/PhysRevE.101.052102} {\bibfield  {journal} {\bibinfo
   {journal} {Physical Review E}\ }\textbf {\bibinfo {volume} {101}},\ \bibinfo
  {pages} {052102} (\bibinfo {year} {2020})}\BibitemShut {NoStop}%
\bibitem [{Note2()}]{Note2}%
  \BibitemOpen
  \bibinfo {note} {For the planted instances studied here with equal numbers of
  constraints and spins (\(\alpha =1\)), the standard semidefinite relaxation
  is exact and can be solved to prescribed accuracy in polynomial time~\cite
  {vandenbergheSemidefiniteProgramming1996}.}\BibitemShut {Stop}%
\bibitem [{\citenamefont {Pei}\ and\ \citenamefont
  {Di~Ventra}(2022)}]{peiNonequilibriumCriticalityEfficient2022a}%
  \BibitemOpen
  \bibfield  {author} {\bibinfo {author} {\bibfnamefont {Y.~R.}\ \bibnamefont
  {Pei}}\ and\ \bibinfo {author} {\bibfnamefont {M.}~\bibnamefont
  {Di~Ventra}},\ }\href {https://doi.org/10.1016/j.physa.2021.126727}
  {\bibfield  {journal} {\bibinfo  {journal} {Physica A: Statistical Mechanics
  and its Applications}\ }\textbf {\bibinfo {volume} {591}},\ \bibinfo {pages}
  {126727} (\bibinfo {year} {2022})}\BibitemShut {NoStop}%
\bibitem [{supplementalMaterial()}]{supplementalMaterial}%
  \BibitemOpen
  \bibinfo {note} {See the Supplemental Material at the end of this paper for
  derivation of the ground-state bond agreement, numerical methods and
  parameter tuning, scaling fits, solution-time distributions, additional
  results at lower constraint density, and avalanche analysis, which includes
  Refs.~\cite{zhuEfficientClusterAlgorithm2015,katzgraberFeedbackoptimizedParallelTempering2006,rozadaEffectsSettingTemperatures2019,akibaOptunaNextgenerationHyperparameter2019,efronBootstrapMethodsAnother1979,
  houdayer2001cluster}.}\BibitemShut {Stop}%
\bibitem [{Note3()}]{Note3}%
  \BibitemOpen
  \bibinfo {note} {Digital memcomputing machines can tolerate substantial
  discretization noise. This robustness can be traced to the topological nature
  of instantonic dynamics, provided numerical integration does not introduce
  additional local minima, which is the case for the forward Euler scheme~\cite
  {zhangDirectedPercolationNumerical2021}. Here, despite a relatively large
  timestep, the ground-state search of the reported benchmarks is
  successful.}\BibitemShut {Stop}%
\bibitem [{\citenamefont {Di~Ventra}\ \emph {et~al.}(2017)\citenamefont
  {Di~Ventra}, \citenamefont {Traversa},\ and\ \citenamefont
  {Ovchinnikov}}]{diventraTopologicalFieldTheory2017}%
  \BibitemOpen
  \bibfield  {author} {\bibinfo {author} {\bibfnamefont {M.}~\bibnamefont
  {Di~Ventra}}, \bibinfo {author} {\bibfnamefont {F.~L.}\ \bibnamefont
  {Traversa}},\ and\ \bibinfo {author} {\bibfnamefont {I.~V.}\ \bibnamefont
  {Ovchinnikov}},\ }\href {https://doi.org/10.1002/andp.201700123} {\bibfield
  {journal} {\bibinfo  {journal} {Annalen der Physik}\ }\textbf {\bibinfo
  {volume} {529}},\ \bibinfo {pages} {1700123} (\bibinfo {year}
  {2017})}\BibitemShut {NoStop}%
\bibitem [{\citenamefont {Di~Ventra}\ and\ \citenamefont
  {Ovchinnikov}(2019)}]{diventraDigitalMemcomputingLogic2019}%
  \BibitemOpen
  \bibfield  {author} {\bibinfo {author} {\bibfnamefont {M.}~\bibnamefont
  {Di~Ventra}}\ and\ \bibinfo {author} {\bibfnamefont {I.~V.}\ \bibnamefont
  {Ovchinnikov}},\ }\href {https://doi.org/10.1016/j.aop.2019.167935}
  {\bibfield  {journal} {\bibinfo  {journal} {Annals of Physics}\ }\textbf
  {\bibinfo {volume} {409}},\ \bibinfo {pages} {167935} (\bibinfo {year}
  {2019})}\BibitemShut {NoStop}%
\bibitem [{Note4()}]{Note4}%
  \BibitemOpen
  \bibinfo {note} {Our simulations suggest nonchaotic long-time dynamics in the
  regimes studied, which we interpret as quasiperiodic motion on an attracting
  torus. Ground-state configurations are reached from all sampled initial
  conditions, including at larger memory rates where the time to solution
  scales exponentially with system size [Fig.~\ref
  {fig:scaling-comparison}(b)]. Such exponential scaling does not, by itself,
  imply chaotic dynamics.}\BibitemShut {Stop}%
\bibitem [{Note5()}]{Note5}%
  \BibitemOpen
  \bibinfo {note} {For \(N=5000\), we estimate a median solution time per
  instance of 13 minutes for our memcomputing implementation on a single NVIDIA
  RTX PRO 6000 Blackwell Server Edition GPU. Extending the fitted curves in
  Fig.~\ref {fig:scaling-comparison}(a) to this size and using the measured
  time per step on the same GPU gives estimated median times of 18,000 years
  for SB and 1.2 million years for both PT and CAC.}\BibitemShut {Stop}%
\bibitem [{\citenamefont {Sipling}\ \emph {et~al.}(2026)\citenamefont
  {Sipling}, \citenamefont {Zhang},\ and\ \citenamefont
  {Di~Ventra}}]{siplingPhasespaceEngineeringCollective2026}%
  \BibitemOpen
  \bibfield  {author} {\bibinfo {author} {\bibfnamefont {C.}~\bibnamefont
  {Sipling}}, \bibinfo {author} {\bibfnamefont {Y.-H.}\ \bibnamefont {Zhang}},\
  and\ \bibinfo {author} {\bibfnamefont {M.}~\bibnamefont {Di~Ventra}},\ }\href
  {https://doi.org/10.1103/f8tv-jv1b} {\bibfield  {journal} {\bibinfo
  {journal} {Physical Review Applied}\ }\textbf {\bibinfo {volume} {25}},\
  \bibinfo {pages} {014048} (\bibinfo {year} {2026})}\BibitemShut {NoStop}%
\bibitem [{\citenamefont {Zapperi}\ \emph {et~al.}(1995)\citenamefont
  {Zapperi}, \citenamefont {Lauritsen},\ and\ \citenamefont
  {Stanley}}]{zapperiSelfOrganizedBranchingProcesses1995}%
  \BibitemOpen
  \bibfield  {author} {\bibinfo {author} {\bibfnamefont {S.}~\bibnamefont
  {Zapperi}}, \bibinfo {author} {\bibfnamefont {K.~B.}\ \bibnamefont
  {Lauritsen}},\ and\ \bibinfo {author} {\bibfnamefont {H.~E.}\ \bibnamefont
  {Stanley}},\ }\href {https://doi.org/10.1103/PhysRevLett.75.4071} {\bibfield
  {journal} {\bibinfo  {journal} {Physical Review Letters}\ }\textbf {\bibinfo
  {volume} {75}},\ \bibinfo {pages} {4071} (\bibinfo {year}
  {1995})}\BibitemShut {NoStop}%
\bibitem [{\citenamefont {Fisher}\ and\ \citenamefont
  {Barber}(1972)}]{fisherScalingTheory1972}%
  \BibitemOpen
  \bibfield  {author} {\bibinfo {author} {\bibfnamefont {M.~E.}\ \bibnamefont
  {Fisher}}\ and\ \bibinfo {author} {\bibfnamefont {M.~N.}\ \bibnamefont
  {Barber}},\ }\href {https://doi.org/10.1103/PhysRevLett.28.1516} {\bibfield
  {journal} {\bibinfo  {journal} {Phys. Rev. Lett.}\ }\textbf {\bibinfo
  {volume} {28}},\ \bibinfo {pages} {1516} (\bibinfo {year}
  {1972})}\BibitemShut {NoStop}%
\bibitem [{\citenamefont {Sethna}\ \emph {et~al.}(2001)\citenamefont {Sethna},
  \citenamefont {Dahmen},\ and\ \citenamefont
  {Myers}}]{sethnaCracklingNoise2001}%
  \BibitemOpen
  \bibfield  {author} {\bibinfo {author} {\bibfnamefont {J.~P.}\ \bibnamefont
  {Sethna}}, \bibinfo {author} {\bibfnamefont {K.~A.}\ \bibnamefont {Dahmen}},\
  and\ \bibinfo {author} {\bibfnamefont {C.~R.}\ \bibnamefont {Myers}},\ }\href
  {https://doi.org/10.1038/35065675} {\bibfield  {journal} {\bibinfo  {journal}
  {Nature}\ }\textbf {\bibinfo {volume} {410}},\ \bibinfo {pages} {242}
  (\bibinfo {year} {2001})}\BibitemShut {NoStop}%
\bibitem [{\citenamefont {Bearden}\ \emph {et~al.}(2019)\citenamefont
  {Bearden}, \citenamefont {Sheldon},\ and\ \citenamefont
  {Di~Ventra}}]{beardenCriticalBranchingProcesses2019}%
  \BibitemOpen
  \bibfield  {author} {\bibinfo {author} {\bibfnamefont {S.~R.~B.}\
  \bibnamefont {Bearden}}, \bibinfo {author} {\bibfnamefont {F.}~\bibnamefont
  {Sheldon}},\ and\ \bibinfo {author} {\bibfnamefont {M.}~\bibnamefont
  {Di~Ventra}},\ }\href {https://doi.org/10.1209/0295-5075/127/30005}
  {\bibfield  {journal} {\bibinfo  {journal} {EPL (Europhysics Letters)}\
  }\textbf {\bibinfo {volume} {127}},\ \bibinfo {pages} {30005} (\bibinfo
  {year} {2019})}\BibitemShut {NoStop}%
\bibitem [{\citenamefont {Ghimenti}\ \emph {et~al.}(2026)\citenamefont
  {Ghimenti}, \citenamefont {Sriram}, \citenamefont {Yamamura}, \citenamefont
  {Mabuchi},\ and\ \citenamefont
  {Ganguli}}]{ghimentiGeometryDynamicsAnnealed2026}%
  \BibitemOpen
  \bibfield  {author} {\bibinfo {author} {\bibfnamefont {F.}~\bibnamefont
  {Ghimenti}}, \bibinfo {author} {\bibfnamefont {A.}~\bibnamefont {Sriram}},
  \bibinfo {author} {\bibfnamefont {A.}~\bibnamefont {Yamamura}}, \bibinfo
  {author} {\bibfnamefont {H.}~\bibnamefont {Mabuchi}},\ and\ \bibinfo {author}
  {\bibfnamefont {S.}~\bibnamefont {Ganguli}},\ }\href
  {https://doi.org/10.1103/k73p-5k1w} {\bibfield  {journal} {\bibinfo
  {journal} {Physical Review E}\ }\textbf {\bibinfo {volume} {113}},\ \bibinfo
  {pages} {054123} (\bibinfo {year} {2026})}\BibitemShut {NoStop}%
\bibitem [{\citenamefont {Vandenberghe}\ and\ \citenamefont
  {Boyd}(1996)}]{vandenbergheSemidefiniteProgramming1996}%
  \BibitemOpen
  \bibfield  {author} {\bibinfo {author} {\bibfnamefont {L.}~\bibnamefont
  {Vandenberghe}}\ and\ \bibinfo {author} {\bibfnamefont {S.}~\bibnamefont
  {Boyd}},\ }\href {https://doi.org/10.1137/1038003} {\bibfield  {journal}
  {\bibinfo  {journal} {SIAM Review}\ }\textbf {\bibinfo {volume} {38}},\
  \bibinfo {pages} {49} (\bibinfo {year} {1996})}\BibitemShut {NoStop}%
\bibitem [{\citenamefont {Zhu}\ \emph {et~al.}(2015)\citenamefont {Zhu},
  \citenamefont {Ochoa},\ and\ \citenamefont
  {Katzgraber}}]{zhuEfficientClusterAlgorithm2015}%
  \BibitemOpen
  \bibfield  {author} {\bibinfo {author} {\bibfnamefont {Z.}~\bibnamefont
  {Zhu}}, \bibinfo {author} {\bibfnamefont {A.~J.}\ \bibnamefont {Ochoa}},\
  and\ \bibinfo {author} {\bibfnamefont {H.~G.}\ \bibnamefont {Katzgraber}},\
  }\href {https://doi.org/10.1103/PhysRevLett.115.077201} {\bibfield  {journal}
  {\bibinfo  {journal} {Physical Review Letters}\ }\textbf {\bibinfo {volume}
  {115}},\ \bibinfo {pages} {077201} (\bibinfo {year} {2015})}\BibitemShut
  {NoStop}%
\bibitem [{\citenamefont {Katzgraber}\ \emph {et~al.}(2006)\citenamefont
  {Katzgraber}, \citenamefont {Trebst}, \citenamefont {Huse},\ and\
  \citenamefont {Troyer}}]{katzgraberFeedbackoptimizedParallelTempering2006}%
  \BibitemOpen
  \bibfield  {author} {\bibinfo {author} {\bibfnamefont {H.~G.}\ \bibnamefont
  {Katzgraber}}, \bibinfo {author} {\bibfnamefont {S.}~\bibnamefont {Trebst}},
  \bibinfo {author} {\bibfnamefont {D.~A.}\ \bibnamefont {Huse}},\ and\
  \bibinfo {author} {\bibfnamefont {M.}~\bibnamefont {Troyer}},\ }\href
  {https://doi.org/10.1088/1742-5468/2006/03/P03018} {\bibfield  {journal}
  {\bibinfo  {journal} {Journal of Statistical Mechanics: Theory and
  Experiment}\ }\textbf {\bibinfo {volume} {2006}},\ \bibinfo {pages} {P03018}
  (\bibinfo {year} {2006})}\BibitemShut {NoStop}%
\bibitem [{\citenamefont {Rozada}\ \emph {et~al.}(2019)\citenamefont {Rozada},
  \citenamefont {Aramon}, \citenamefont {Machta},\ and\ \citenamefont
  {Katzgraber}}]{rozadaEffectsSettingTemperatures2019}%
  \BibitemOpen
  \bibfield  {author} {\bibinfo {author} {\bibfnamefont {I.}~\bibnamefont
  {Rozada}}, \bibinfo {author} {\bibfnamefont {M.}~\bibnamefont {Aramon}},
  \bibinfo {author} {\bibfnamefont {J.}~\bibnamefont {Machta}},\ and\ \bibinfo
  {author} {\bibfnamefont {H.~G.}\ \bibnamefont {Katzgraber}},\ }\href
  {https://doi.org/10.1103/PhysRevE.100.043311} {\bibfield  {journal} {\bibinfo
   {journal} {Physical Review E}\ }\textbf {\bibinfo {volume} {100}},\ \bibinfo
  {pages} {043311} (\bibinfo {year} {2019})}\BibitemShut {NoStop}%
\bibitem [{\citenamefont {Akiba}\ \emph {et~al.}(2019)\citenamefont {Akiba},
  \citenamefont {Sano}, \citenamefont {Yanase}, \citenamefont {Ohta},\ and\
  \citenamefont {Koyama}}]{akibaOptunaNextgenerationHyperparameter2019}%
  \BibitemOpen
  \bibfield  {author} {\bibinfo {author} {\bibfnamefont {T.}~\bibnamefont
  {Akiba}}, \bibinfo {author} {\bibfnamefont {S.}~\bibnamefont {Sano}},
  \bibinfo {author} {\bibfnamefont {T.}~\bibnamefont {Yanase}}, \bibinfo
  {author} {\bibfnamefont {T.}~\bibnamefont {Ohta}},\ and\ \bibinfo {author}
  {\bibfnamefont {M.}~\bibnamefont {Koyama}},\ }in\ \href
  {https://doi.org/10.1145/3292500.3330701} {\emph {\bibinfo {booktitle}
  {Proceedings of the 25th ACM SIGKDD International Conference on Knowledge
  Discovery \& Data Mining}}}\ (\bibinfo  {publisher} {Association for
  Computing Machinery},\ \bibinfo {year} {2019})\ pp.\ \bibinfo {pages}
  {2623--2631}\BibitemShut {NoStop}%
\bibitem [{\citenamefont {Efron}(1979)}]{efronBootstrapMethodsAnother1979}%
  \BibitemOpen
  \bibfield  {author} {\bibinfo {author} {\bibfnamefont {B.}~\bibnamefont
  {Efron}},\ }\href {https://doi.org/10.1214/aos/1176344552} {\bibfield
  {journal} {\bibinfo  {journal} {The Annals of Statistics}\ }\textbf {\bibinfo
  {volume} {7}},\ \bibinfo {pages} {1} (\bibinfo {year} {1979})}\BibitemShut
  {NoStop}%
\bibitem [{\citenamefont {Houdayer}(2001)}]{houdayer2001cluster}%
  \BibitemOpen
  \bibfield  {author} {\bibinfo {author} {\bibfnamefont {J.}~\bibnamefont
  {Houdayer}},\ }\href {https://doi.org/10.1007/PL00011151} {\bibfield
  {journal} {\bibinfo  {journal} {The European Physical Journal B-Condensed
  Matter and Complex Systems}\ }\textbf {\bibinfo {volume} {22}},\ \bibinfo
  {pages} {479} (\bibinfo {year} {2001})}\BibitemShut {NoStop}%
\bibitem [{\citenamefont {Zhang}\ and\ \citenamefont
  {Di~Ventra}(2021)}]{zhangDirectedPercolationNumerical2021}%
  \BibitemOpen
  \bibfield  {author} {\bibinfo {author} {\bibfnamefont {Y.-H.}\ \bibnamefont
  {Zhang}}\ and\ \bibinfo {author} {\bibfnamefont {M.}~\bibnamefont
  {Di~Ventra}},\ }\href {https://doi.org/10.1063/5.0045375} {\bibfield
  {journal} {\bibinfo  {journal} {Chaos: An Interdisciplinary Journal of
  Nonlinear Science}\ }\textbf {\bibinfo {volume} {31}},\ \bibinfo {pages}
  {063127} (\bibinfo {year} {2021})}\BibitemShut {NoStop}%
\bibitem [{\citenamefont {Sheldon}\ \emph {et~al.}(2019)\citenamefont
  {Sheldon}, \citenamefont {Traversa},\ and\ \citenamefont
  {Di~Ventra}}]{sheldonTamingNonconvexLandscape2019}%
  \BibitemOpen
  \bibfield  {author} {\bibinfo {author} {\bibfnamefont {F.}~\bibnamefont
  {Sheldon}}, \bibinfo {author} {\bibfnamefont {F.~L.}\ \bibnamefont
  {Traversa}},\ and\ \bibinfo {author} {\bibfnamefont {M.}~\bibnamefont
  {Di~Ventra}},\ }\href {https://doi.org/10.1103/PhysRevE.100.053311}
  {\bibfield  {journal} {\bibinfo  {journal} {Physical Review E}\ }\textbf
  {\bibinfo {volume} {100}},\ \bibinfo {pages} {053311} (\bibinfo {year}
  {2019})}\BibitemShut {NoStop}%
\bibitem [{\citenamefont {Das}\ \emph {et~al.}(2017)\citenamefont {Das},
  \citenamefont {Saiki}, \citenamefont {Sander},\ and\ \citenamefont
  {Yorke}}]{dasQuantitativeQuasiperiodicity2017}%
  \BibitemOpen
  \bibfield  {author} {\bibinfo {author} {\bibfnamefont {S.}~\bibnamefont
  {Das}}, \bibinfo {author} {\bibfnamefont {Y.}~\bibnamefont {Saiki}}, \bibinfo
  {author} {\bibfnamefont {E.}~\bibnamefont {Sander}},\ and\ \bibinfo {author}
  {\bibfnamefont {J.~A.}\ \bibnamefont {Yorke}},\ }\href
  {https://doi.org/10.1088/1361-6544/aa84c2} {\bibfield  {journal} {\bibinfo
  {journal} {Nonlinearity}\ }\textbf {\bibinfo {volume} {30}},\ \bibinfo
  {pages} {4111} (\bibinfo {year} {2017})}\BibitemShut {NoStop}%
\bibitem [{\citenamefont {Primosch}\ \emph {et~al.}(2023)\citenamefont
  {Primosch}, \citenamefont {Zhang},\ and\ \citenamefont
  {Di~Ventra}}]{primoschSelfaveragingDigitalMemcomputing2023}%
  \BibitemOpen
  \bibfield  {author} {\bibinfo {author} {\bibfnamefont {D.}~\bibnamefont
  {Primosch}}, \bibinfo {author} {\bibfnamefont {Y.-H.}\ \bibnamefont
  {Zhang}},\ and\ \bibinfo {author} {\bibfnamefont {M.}~\bibnamefont
  {Di~Ventra}},\ }\href {https://doi.org/10.1103/PhysRevE.108.034306}
  {\bibfield  {journal} {\bibinfo  {journal} {Phys. Rev. E}\ }\textbf {\bibinfo
  {volume} {108}},\ \bibinfo {pages} {034306} (\bibinfo {year}
  {2023})}\BibitemShut {NoStop}%
\bibitem [{\citenamefont {Whitmore}\ and\ \citenamefont
  {Seshadri}(1987)}]{whitmoreHeuristicDerivationInverse1987}%
  \BibitemOpen
  \bibfield  {author} {\bibinfo {author} {\bibfnamefont {G.~A.}\ \bibnamefont
  {Whitmore}}\ and\ \bibinfo {author} {\bibfnamefont {V.}~\bibnamefont
  {Seshadri}},\ }\href {https://doi.org/10.1080/00031305.1987.10475503}
  {\bibfield  {journal} {\bibinfo  {journal} {The American Statistician}\
  }\textbf {\bibinfo {volume} {41}},\ \bibinfo {pages} {280} (\bibinfo {year}
  {1987})}\BibitemShut {NoStop}%
\bibitem [{\citenamefont {Aharony}\ and\ \citenamefont
  {Harris}(1996)}]{aharonyAbsenceSelfAveragingUniversal1996}%
  \BibitemOpen
  \bibfield  {author} {\bibinfo {author} {\bibfnamefont {A.}~\bibnamefont
  {Aharony}}\ and\ \bibinfo {author} {\bibfnamefont {A.~B.}\ \bibnamefont
  {Harris}},\ }\href {https://doi.org/10.1103/PhysRevLett.77.3700} {\bibfield
  {journal} {\bibinfo  {journal} {Physical Review Letters}\ }\textbf {\bibinfo
  {volume} {77}},\ \bibinfo {pages} {3700} (\bibinfo {year}
  {1996})}\BibitemShut {NoStop}%
\bibitem [{\citenamefont {Wiseman}\ and\ \citenamefont
  {Domany}(1995)}]{wisemanLackSelfaveragingCritical1995}%
  \BibitemOpen
  \bibfield  {author} {\bibinfo {author} {\bibfnamefont {S.}~\bibnamefont
  {Wiseman}}\ and\ \bibinfo {author} {\bibfnamefont {E.}~\bibnamefont
  {Domany}},\ }\href {https://doi.org/10.1103/PhysRevE.52.3469} {\bibfield
  {journal} {\bibinfo  {journal} {Physical Review E}\ }\textbf {\bibinfo
  {volume} {52}},\ \bibinfo {pages} {3469} (\bibinfo {year}
  {1995})}\BibitemShut {NoStop}%
\end{thebibliography}%

\clearpage

\appendix

\renewcommand{\theequation}{A\arabic{equation}}
\setcounter{equation}{0}
\renewcommand{\theHfigure}{endmatter.\arabic{figure}}

\begin{center}
    \pdfbookmark[1]{End Matter}{endmatter}
    {\large \bf End Matter}
\end{center}

\refstepcounter{section}
\label{sec:endmatter-instances}
\pdfbookmark[2]{Fully connected Ising spin-glass instances}{endmatter.instances}
{\it Fully connected Ising spin-glass instances---}We use the Wishart planted ensemble (WPE) instances introduced by Hamze {\it et~al.}~\cite{hamzeWishartPlantedEnsemble2020}. Given a planted configuration \(\boldsymbol{\sigma}^{*}\in\{-1,+1\}^{N}\), we construct
\begin{equation*}
W=\sqrt{\frac{N}{N-1}}
\left(I-\frac{\boldsymbol{\sigma}^{*}(\boldsymbol{\sigma}^{*})^{\mathsf T}}{N}\right)Z,
\end{equation*}
where \(Z\) is an \(N\times M\) matrix with independent entries \(Z_{i\mu}\sim\mathcal{N}(0,1)\), \(I\) is the identity matrix, and $M = \alpha N$ is the number of constraints. The couplings are
\begin{equation*}
J_{ij}=-\frac{1}{N}(WW^{\mathsf T})_{ij},
\qquad i\ne j,
\end{equation*}
with \(J_{ii}=0\). The normalization ensures an extensive ground-state energy at fixed constraint density \(\alpha=M/N\). By construction, \(W^{\mathsf T}\boldsymbol{\sigma}^{*}=0\), ensuring that \(\boldsymbol{\sigma}^{*}\) is a ground state with known energy. For this continuous Gaussian construction, the planted ground state is unique up to global spin reversal with probability one. We focus on \(\alpha=1\), corresponding to equal numbers of constraints and spins. At \(\alpha=1\), the standard semidefinite relaxation is exact and can be solved to prescribed accuracy in polynomial time~\cite{vandenbergheSemidefiniteProgramming1996}. However, we emphasize that our memcomputing equations do not implement a solver for this relaxation. Instead, they describe coupled dynamics of spins and slow memory variables that search for ground states. Additional results for these instances with \(\alpha<1\) are presented in the SM~\cite{supplementalMaterial} (Fig.~\ref{fig:sm-alpha09-scaling}).

\refstepcounter{section}
\label{sec:endmatter-equations}
\pdfbookmark[2]{The memcomputing equations}{endmatter.equations}
{\it The memcomputing equations---}Following the Hamiltonian approach of Pei and Di Ventra~\cite{peiNonequilibriumCriticalityEfficient2022a}, the coupled spin and memory dynamics presented in the main text can be understood in the context of the following continuously relaxed spin-glass Hamiltonian
\begin{equation*}
H(\boldsymbol{s};\boldsymbol{x})=-\sum_{i<j}\bigg( J_{ij}s_is_j - \frac{1}{2}\frac{\kappa}{\sqrt N}|J_{ij}|x_{ij} \Big(s_i^2 + s_j^2\Big) \bigg),
\end{equation*}

\noindent where $x_{ij}$ are additional slow degrees of freedom that supply memory to the system. By considering them to be approximately constant over the spins' dynamic time scale, we can define the spin dynamics introduced in the main text, with the spin derivative evaluated at fixed memories
\begin{equation*}
\dot{s}_i
=-\nabla_{s_i}H=\sum_{j\ne i}J_{ij}s_j
-\frac{\kappa}{\sqrt N}s_i\sum_{j\ne i}|J_{ij}|x_{ij}.
\end{equation*}

These dynamics contain both a gradient term, $J_{ij}s_j$, which seeks to decrease the local energy of the spins, and a damping term, $\frac{\kappa}{\sqrt N}s_i |J_{ij}| x_{ij}$, which enables spins to flip more easily, depending on the memory of the corresponding interaction. Note that this is equivalent to the formulation of Sheldon {\it et~al.}~\cite{sheldonTamingNonconvexLandscape2019}, where their gradient and ``rigidity'' contributions combine into a gradient term plus memory-dependent damping, as follows (with \(a_N=\kappa/\sqrt N\))

\begin{equation*}
\begin{aligned}
&(1-a_Nx_{ij})J_{ij}s_j
+a_N|J_{ij}|x_{ij}\bigl[\operatorname{sgn}(J_{ij})s_j-s_i\bigr]\\
&\qquad=J_{ij}s_j-a_Ns_i|J_{ij}|x_{ij}.
\end{aligned}
\end{equation*}

For the WPE at \(\alpha=1\), typical couplings scale as \(N^{-1/2}\). Their signs allow cancellations in the gradient term, whereas their magnitudes add in the damping term. The additional factor \(N^{-1/2}\) therefore keeps both terms of order one and the memory contribution to the Hamiltonian at most extensive, consistent with the extensive ground-state energy.

We then supply the memory variables with their own dynamics in order to continuously transform the local minima of the original phase space into saddle points in the extended spin-memory phase space:
\begin{align*}
\dot{x}_{ij}
&=\frac{\gamma}{N}
\left[\operatorname{sgn}(J_{ij})s_i s_j-\frac{1}{\sqrt{N}}\right].
\end{align*}

These dynamics remain slow relative to the spins as long as $\gamma$ is sufficiently small. The first term $\operatorname{sgn}(J_{ij})s_is_j$ measures the agreement between two spins and their corresponding ferromagnetic/antiferromagnetic interaction $J_{ij}$. When this agreement exceeds the threshold \(N^{-1/2}\), the corresponding memory variable grows, subject to its bounds. This threshold is motivated by the ensemble-averaged agreement in the planted binary ground state of the WPE, which satisfies \(\mathbb{E}_{\mathrm{WPE}}[\operatorname{sgn}(J_{ij})\sigma_i^{*}\sigma_j^{*}]\sim\sqrt{2/\pi}\,N^{-1/2}\) at \(\alpha=1\) as \(N\to\infty\). The expectation is over WPE instances. We retain this size dependence and choose a unit prefactor for the threshold. The analytical calculation of this ground-state average is provided in the SM~\cite{supplementalMaterial} (Sec.~\ref{sec:sm-ground-state-agreement}).

The factor \(1/N\) in the memory rate helps keep the typical waiting time between successive avalanches roughly constant as the system grows, preserving their separation. This size dependence and the merging of avalanches without this normalization are examined in the SM~\cite{supplementalMaterial} (Sec.~\ref{sec:sm-memory-rate-normalization} and Fig.~\ref{fig:sm-memory-rate-normalization}).

\refstepcounter{section}
\label{sec:endmatter-occupancy}
\pdfbookmark[2]{Ground-state occupancy}{endmatter.occupancy}
{\it Ground-state occupancy---}Theoretical work on digital memcomputing machines describes instantonic transitions toward fixed points representing solutions~\cite{diventraDigitalMemcomputingLogic2019}. However, since the attractor of our spin-memory dynamics is a quasiperiodic orbit, approaching the attractor need not coincide with visiting a ground state. In order to characterize ground-state visits, we continue the simulations for extended times after the first solution is found and measure the fraction of time spent in ground-state configurations.

\begin{figure}[htbp]
\centering
\makebox[\columnwidth][c]{\hspace*{-4mm}\includegraphics[width=85mm]{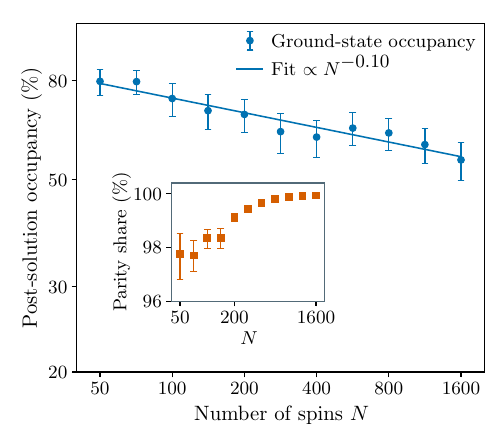}\hspace*{4mm}}
\caption{\textbf{Ground-state occupancy.} Ground-state occupancy after the first solution is found for WPE instances at \(\alpha=1\), with 100 instances per size. Blue circles show the ground-state occupancy \(f_{\mathrm{GS}}\), defined as the total time spent in either ground state divided by the total observation time after the first solution, pooled across instances. The solid curve shows the fit \(f_{\mathrm{GS}}(N)=1.17N^{-0.10}\). The inset shows the fraction of ground-state time spent in the dominant ground state, identified separately for each instance before pooling. Error bars show 95\% confidence intervals obtained by resampling whole instances. Simulations use \(\gamma=0.02\), with a total number of integration steps approximately 20 times the 75th-percentile number of steps to solution for the memcomputing dynamics in Fig.~\ref{fig:scaling-comparison}(a).}
\label{fig:ground-state-occupancy}
\end{figure}

Figure~\ref{fig:ground-state-occupancy} shows the ground-state occupancy pooled across 100 instances at each size. This occupancy decreases approximately as \(N^{-0.10}\), remaining about \(55\%\) at \(N=1600\). The long-time occupancy measures the fraction of the quasiperiodic attractor associated with ground states, weighted by the time the dynamics spend in each region~\cite{dasQuantitativeQuasiperiodicity2017}. These measurements complement the instanton-counting argument by showing that ground-state occupancy decreases only as a power law over the investigated sizes.

The inset of Fig.~\ref{fig:ground-state-occupancy} compares the time spent in the two symmetry-related ground states. For each instance, we identify the ground state that was visited the longest before pooling across instances. Its share increases from approximately \(97.8\%\) at \(N=100\) to \(99.93\%\) at \(N=1600\). Even though one ground state already dominates at the smallest size, the increasing asymmetry suggests that the sampled trajectory becomes concentrated in a region of phase space associated mainly with one ground state as the system size grows.

\begin{figure}[t]
\centering
\includegraphics[width=85mm]{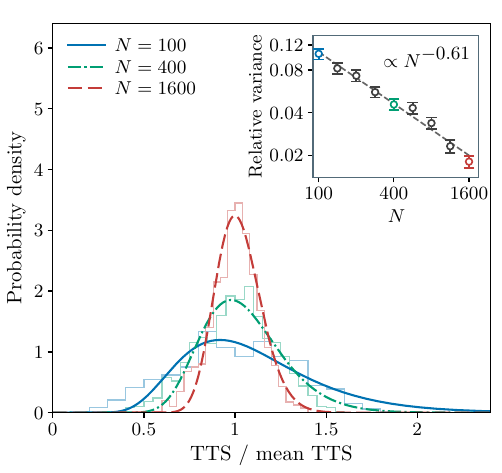}
\caption{\textbf{Self-averaging of the time to solution.} Distributions of the time to solution (TTS) required by the spin-memory dynamics to first reach a ground state, normalized by the mean at each system size, for WPE instances at \(\alpha=1\). Each size includes 1,000 independent instances, all successfully solved. Histograms show the empirical distributions for \(N=100\), \(400\), and \(1600\), and smooth curves show inverse-Gaussian fits. The inset shows the relative variance calculated directly from the number of steps measured for each instance. The dashed line shows a power-law fit proportional to \(N^{-0.61}\). Error bars show 95\% bootstrap confidence intervals obtained by resampling instances. Simulations are for \(\gamma=0.002\).}
\label{fig:self-averaging}
\end{figure}

\refstepcounter{section}
\label{sec:endmatter-self-averaging}
\pdfbookmark[2]{Self-averaging of the time to solution}{endmatter.self-averaging}
{\it Self-averaging of the time to solution---}Self-averaging of the time to solution has previously been observed in digital memcomputing machines solving 3-SAT instances~\cite{primoschSelfaveragingDigitalMemcomputing2023}. Figure~\ref{fig:self-averaging} shows results consistent with self-averaging over the investigated sizes for our spin-memory dynamics. We measure the number of integration steps required to first reach a ground state for 1,000 independent WPE instances at each system size, with \(\alpha=1\). All 1,000 instances are solved at every size. Dividing the number of steps by its mean at each size yields distributions that become increasingly concentrated around one.

The inverse-Gaussian curves in Fig.~\ref{fig:self-averaging} are motivated by a first-passage model used in the memcomputing literature, which represents progress toward a solution as drift with fluctuations~\cite{primoschSelfaveragingDigitalMemcomputing2023,whitmoreHeuristicDerivationInverse1987}.

The inset of Fig.~\ref{fig:self-averaging} shows the relative variance, defined as the variance of the number of steps divided by the square of its mean. This quantity is calculated directly from the individual observations, independently of histogram binning and the inverse-Gaussian fits. It decreases approximately as \(N^{-0.61}\) over the investigated sizes. This decrease is slower than \(N^{-1}\), consistent with weak self-averaging~\cite{aharonyAbsenceSelfAveragingUniversal1996,primoschSelfaveragingDigitalMemcomputing2023,wisemanLackSelfaveragingCritical1995}. The fluctuations therefore become smaller relative to the mean as the system grows, making the mean time to solution more representative of the sampled instances.

\clearpage

\makeatletter
\def\@hangfrom@section#1#2#3{\@hangfrom{#1#2}\MakeTextUppercase{#3}}
\let\@sectioncntformat\@seccntformat
\@removefromreset{equation}{section}
\makeatother
\setcounter{secnumdepth}{2}
\setcounter{section}{0}
\setcounter{subsection}{0}
\setcounter{subsubsection}{0}
\renewcommand{\thesection}{\Roman{section}}
\renewcommand{\thesubsection}{\Alph{subsection}}
\renewcommand{\thesubsubsection}{\arabic{subsubsection}}
\setcounter{equation}{0}
\setcounter{figure}{0}
\setcounter{table}{0}
\renewcommand{\theequation}{S\arabic{equation}}
\renewcommand{\thefigure}{S\arabic{figure}}
\renewcommand{\thetable}{S\arabic{table}}
% Distinct hyperlink destinations despite resetting the printed counters.
\renewcommand{\theHsection}{supp.\arabic{section}}
\renewcommand{\theHsubsection}{\theHsection.\arabic{subsection}}
\renewcommand{\theHsubsubsection}{\theHsubsection.\arabic{subsubsection}}
\renewcommand{\theHequation}{supp.\arabic{equation}}
\renewcommand{\theHfigure}{supp.\arabic{figure}}
\renewcommand{\theHtable}{supp.\arabic{table}}

\begin{bibunit}[apsrev4-2]
% Separate SM citation labels and hyperlink destinations from the main list.
\makeatletter
\def\@extra@b@citeb{.supp}
\def\@extra@binfo{.supp}
\makeatother
\onecolumngrid
\pagenumbering{arabic}
\begin{center}
\pdfbookmark[0]{Supplemental Material}{supplemental}
{\large\bfseries Supplemental Material for\par}
\vspace{0.35em}
{\large\bfseries Efficient ground-state search of fully connected spin glasses with memcomputing\par}
\vspace{0.75em}
Valerian Demaurex, Chesson Sipling, and Massimiliano Di Ventra\par
\vspace{0.35em}
{\small\itshape Department of Physics, University of California San Diego, La Jolla, CA 92093, USA\par}
\end{center}
\twocolumngrid

\begingroup
\section{Ground-state bond agreement in the Wishart planted ensemble}
\label{sec:sm-ground-state-agreement}

The memory equation~(\ref{eq:spin-memory-dynamics-1}) in the main text uses a threshold proportional to \(N^{-1/2}\). To motivate this size dependence, we calculate the mean bond agreement in the planted ground state of the Wishart planted ensemble (WPE). The bond agreement is defined as \(\operatorname{sgn}(J_{ij})\sigma_i^*\sigma_j^*\), which equals \(+1\) for a satisfied bond and \(-1\) for an unsatisfied bond. For a fixed pair \(i\ne j\), define \(A_{N,M}=\mathbb E_{\mathrm{WPE}}[\operatorname{sgn}(J_{ij})\sigma_i^*\sigma_j^*]\), where \(M=\alpha N\) is the number of constraints. The expectation is over WPE instances with a fixed planted configuration.

From the WPE construction in the End Matter, the variables \(X_\mu=\sigma_i^*W_{i\mu}\) and \(Y_\mu=\sigma_j^*W_{j\mu}\) are jointly Gaussian with zero means, unit variances, and correlation
\begin{equation*}
\rho=\mathbb E[X_\mu Y_\mu]=-\frac{1}{N-1},
\end{equation*}
while
\begin{equation*}
J_{ij}\sigma_i^*\sigma_j^*
=-\frac1N\sum_{\mu=1}^{M}X_\mu Y_\mu.
\end{equation*}
Pairs \((X_\mu, Y_\mu)\) with different \(\mu\) are independent. We may therefore write \(Y_\mu=\rho X_\mu+\sqrt{1-\rho^2}\,\eta_\mu\), where the \(\eta_\mu\) are independent standard Gaussian variables, independent of \(\boldsymbol X\).

Define \(T=\sum_\mu X_\mu Y_\mu\) and \(Q=\sum_\mu X_\mu^2\). For fixed \(\boldsymbol X\), the sum \(\sum_\mu X_\mu \eta_\mu\) is exactly Gaussian with mean zero and variance \(Q\). Hence
\begingroup
\begin{equation*}
T\mid\boldsymbol X
\sim\mathcal N\!\left(\rho Q,(1-\rho^2)Q\right).
\end{equation*}
\endgroup
A bond is satisfied in the planted configuration when \(T<0\). For \(N>2\) and \(M\geq1\), its mean agreement is thus
\begin{equation*}
\begin{aligned}
A_{N,M}
&=2\Pr(T<0)-1\\
&=\mathbb E_Q\!\left[
2\Phi\!\left(\sqrt{\frac{Q}{N(N-2)}}\right)-1
\right],
\end{aligned}
\end{equation*}
where \(\Phi\) is the standard normal cumulative distribution function. This finite-size expression is exact.

\begingroup
For \(N\to\infty\) at fixed \(\alpha>0\), \(Q\) is typically of order \(M=\alpha N\), so the argument of \(\Phi\) is of order \(N^{-1/2}\). The leading behavior therefore follows from \(2\Phi(z)-1\sim\sqrt{2/\pi}\,z\) as \(z\to0\). Since \(Q\) is the sum of \(M\) independent squared standard Gaussian variables, \(\mathbb E[\sqrt Q]\sim\sqrt M\) as \(M\to\infty\). Thus,
\begin{equation}
\begin{aligned}
A_{N,M}
&\sim\sqrt{\frac{2}{\pi}}\,
\frac{\mathbb E[\sqrt Q]}{\sqrt{N(N-2)}}\\
&\sim\sqrt{\frac{2\alpha}{\pi}}\,N^{-1/2}.
\end{aligned}
\end{equation}

At \(\alpha=1\), this gives \(A_{N,N}\sim\sqrt{2/\pi}\,N^{-1/2}\). We use the same size dependence for the memory threshold, with a unit prefactor.
\par
\endgroup
\par
\endgroup

\section{Numerical methods and parameter tuning}
\label{sec:sm-numerical-methods}

For our spin-memory dynamics, we use the equations, initialization, and integration procedure presented in the main text. Simulations use double precision, without restarts. The ground-state energy criterion is checked after every integration step.

\subsection{Parallel tempering}
\label{sec:sm-pt}

We use parallel tempering (PT) following the replica-exchange algorithm of Hukushima and Nemoto~\cite{hukushimaExchangeMonteCarlo1996}. For each Ising instance, we simulate $R=64$ replicas at different temperatures, initialized with independent random spins. Each sweep attempts to flip every spin once in a fixed sequential order. For the Hamiltonian defined in the main text, the energy change associated with flipping spin $i$ and its acceptance probability are
\begin{equation*}
\begin{aligned}
\Delta H_i &= 2\sigma_i\sum_{j\ne i}J_{ij}\sigma_j,\\
P_{\mathrm{flip}} &= \min\{1,\exp(-\Delta H_i/T)\}.
\end{aligned}
\end{equation*}
After each sweep across all replicas, we attempt exchanges between neighboring temperatures, alternating between the disjoint pairs $(1,2),(3,4),\ldots$ and $(2,3),(4,5),\ldots$. For replicas with energies $H_r$ and $H_{r+1}$ and inverse temperatures $\beta_r=T_r^{-1}$ and $\beta_{r+1}=T_{r+1}^{-1}$, the exchange probability is
\begin{equation*}
P_{\mathrm{ex}} = \min\!\left\{1,\exp\!\left[(\beta_r-\beta_{r+1})(H_r-H_{r+1})\right]\right\}.
\end{equation*}
We do not use Houdayer cluster moves~\cite{houdayer2001cluster, zhuEfficientClusterAlgorithm2015} because, on a fully connected graph, all spins that disagree between two replicas form a single connected cluster. Flipping this cluster in both replicas simply exchanges their configurations and therefore generates no new configurations.

{\it Parameter tuning---}Initial studies explored 32, 64, and 128 replicas, different temperature ranges, and fixed and calibrated temperature ladders. We looked at single-spin acceptance rates as a function of temperature, exchange acceptance rates between neighboring temperatures, replica-flow profiles, and the numbers and durations of round trips from the coldest temperature to the hottest one and back. These measurements were used to assess transport along the temperature ladder and study bottlenecks. For the scaling benchmarks in the main text, we chose 64 replicas with fixed temperature endpoints $T_{\min}=0.125$ and $T_{\max}=2$, calibrating the interior temperatures separately at each system size.

{\it Temperature-ladder calibration---}We use replica-flow feedback adapted from Katzgraber {\it et~al.}~\cite{katzgraberFeedbackoptimizedParallelTempering2006}. Its application to optimization was studied by Rozada {\it et~al.}~\cite{rozadaEffectsSettingTemperatures2019}. Starting from a geometric temperature ladder, we perform 5,000 sweeps per replica on 100 independent training instances, excluding the first 500 sweeps from the feedback measurements. Replicas are labeled according to which temperature endpoint they visited most recently. At each temperature $T_r$, we calculate the fraction of labeled observations associated with the cold endpoint. To obtain a single ladder shared across instances, we choose to average this fraction equally across training instances, obtaining the mean flow profile $f_r$.

We fit the measured profile \(f_r\) with a nonincreasing profile \(\tilde f_r\), minimizing the sum of squared differences between them (isotonic regression). Following the feedback density rule of Katzgraber {\it et~al.}~\cite{katzgraberFeedbackoptimizedParallelTempering2006}, we construct the updated ladder from a density that is constant between neighboring temperatures, defined on each interval $T_r\leq T<T_{r+1}$ by
\begin{equation*}
\rho(T) = C\,\frac{\sqrt{\tilde f_r-\tilde f_{r+1}}}{T_{r+1}-T_r},
\end{equation*}
where $C$ normalizes the density over $[T_{\min},T_{\max}]$. We place the updated interior temperatures at cumulative probabilities $(r-1)/(R-1)$, for $r=2,\ldots,R-1$, while keeping both endpoints fixed.

We perform one calibration round, consisting of a flow measurement followed by a single temperature-ladder update, and keep the resulting ladder fixed during the production runs used for the scaling benchmark. All production instances at a given size share this ladder and use fresh random spins on an independent instance batch. Parameter exploration and calibration costs are excluded from the reported steps to solution.

{\it Scaling benchmark---}The PT curve in Fig.~\ref{fig:scaling-comparison}(a) uses 100 production instances at each size $N=100,150,\ldots,750$. Success is defined as the first visit by any replica to a configuration satisfying the ground-state energy criterion specified in the main text. Configurations visited during a sweep are included. Calculations use double precision.

We report steps to solution in replica sweeps. A first hit (i.e., the first configuration satisfying the energy criterion) during sweep $k$ contributes $64k$ steps, excluding exchange attempts. The median and quartiles are the 50th, 25th, and 75th sorted values of the steps to solution among all 100 instances. Runs stop when at least 75 instances have been solved.

\subsection{Simulated bifurcation}
\label{sec:sm-sb}

We use the discrete simulated bifurcation algorithm introduced by Goto {\it et~al.}~\cite{gotoHighperformanceCombinatorialOptimization2021}, referred to as SB in the main text. Each spin is represented by a continuous position $x_i\in[-1,1]$ and an auxiliary momentum $y_i\in\mathbb{R}$. With the parameter $a_0$ of the original formulation set to one, one integration update consists of a momentum update followed by a position update,
\begingroup
\makeatletter
\let\smOriginalTagForm\tagform@
\renewcommand{\tagform@}[1]{\smOriginalTagForm{#1}}
\makeatother
\begin{equation}
\begin{aligned}
\widetilde y_i &= y_i^{(k)}+\Delta t\Bigl[-(1-a_k)x_i^{(k)}\\
&\qquad{}+c\sum_{j\ne i}J_{ij}\operatorname{sgn}(x_j^{(k)})\Bigr],\\
\widetilde x_i &= x_i^{(k)}+\Delta t\,\widetilde y_i .
\end{aligned}
\label{eq:sm-sb-updates}
\end{equation}
\endgroup
Here, $a_k$ is the pump parameter and $\Delta t$ is the integration timestep. After each update, we impose perfectly inelastic boundaries at $x_i=\pm1$. If $|\widetilde x_i|>1$, we set $x_i^{(k+1)}=\operatorname{sgn}(\widetilde x_i)$ and $y_i^{(k+1)}=0$. Otherwise, we keep the proposed position and momentum. The interaction coefficient is
\begin{equation}
\begin{aligned}
c &= \frac{g}{J_{\mathrm{rms}}\sqrt N},\\
J_{\mathrm{rms}} &= \sqrt{\frac{1}{N(N-1)}\sum_{i\ne j}J_{ij}^{\,2}},
\end{aligned}
\label{eq:sm-sb-normalization}
\end{equation}
where $g$ is a dimensionless gain. We keep the coupling normalization of Goto {\it et~al.}\ and select $g$ with the tuning procedure described below. The normalization is computed separately for each instance.

At the beginning of each attempt, positions and momenta are drawn independently from a uniform distribution over $[-0.1,0.1]$. During an attempt of $L$ updates, the pump follows $a_k=k/(L-1)$, with $k=0,\ldots,L-1$. After $L$ updates, unsolved instances are restarted with fresh positions and momenta, and the pump returns to zero. Binary configurations are obtained by assigning $\sigma_i=+1$ when $x_i\geq0$ and $\sigma_i=-1$ otherwise. In the interaction term of Eq.~\eqref{eq:sm-sb-updates}, we use $\operatorname{sgn}(0)=0$. Energies are computed using the original couplings $J_{ij}$.

\begin{table*}[t]
\caption{Fitted coefficients for the curves in Fig.~\ref{fig:scaling-comparison}(a,b), rounded to six significant figures. Step counts follow the conventions defined in Sec.~\ref{sec:sm-numerical-methods}. A dash indicates that \(b\) does not enter the power-law fit.}
\label{tab:scaling-fits}
\begin{ruledtabular}
\begin{tabular}{cllcrrr}
Panel & Method / memory rate & Fit form & \(N\) range & \(A\) & \(b\) & \(p\) \\
\hline
(a) & Memcomputing, \(\gamma=0.02\) & \(AN^p\) & 50--5000 & 2.19581 & --- & 1.37304 \\
(a) & PT & \(A\exp(bN^p)\) & 100--750 & 11.5922 & 0.473969 & 0.500589 \\
(a) & SB & \(A\exp(bN^p)\) & 100--750 & 0.0132047 & 2.41196 & 0.326426 \\
(a) & CAC & \(A\exp(bN^p)\) & 100--1600 & 244.307 & 0.00455166 & 1.04477 \\
(b) & \(\gamma=0.002\) & \(AN^p\) & 50--1937 & 17.0971 & --- & 1.36286 \\
(b) & \(\gamma=0.004\) & \(AN^p\) & 50--1937 & 8.69610 & --- & 1.36575 \\
(b) & \(\gamma=0.01\) & \(AN^p\) & 50--1937 & 4.16382 & --- & 1.35262 \\
(b) & \(\gamma=0.02\) & \(AN^p\) & 50--1937 & 2.36628 & --- & 1.35891 \\
(b) & \(\gamma=1\) & \(A\exp(bN^p)\) & 50--1937 & 1.42891 & 1.83093 & 0.264041 \\
\end{tabular}
\end{ruledtabular}
\end{table*}

{\it Parameter tuning---}We tuned the gain and the restart interval using WPE instances at $N=200$ and $\alpha=1$, with $\Delta t=0.5$ fixed during the search. We evaluated 400 candidate parameter configurations using the multivariate tree-structured Parzen estimator implemented in Optuna~\cite{akibaOptunaNextgenerationHyperparameter2019}. The gain was searched logarithmically over $g\in[0.1,3]$, and the attempt length was selected from 100, 250, 500, 1,000, 2,000, 4,000, 8,000, 16,000, 32,000, and 50,000 updates.

Each candidate was evaluated on the same 100 training instances with a total budget of 50,000 integration updates per instance, including restarts. Candidates were ranked by the number of solved instances. The four best distinct configurations were then evaluated on a separate batch of 100 validation instances using the same budget and ranking criterion. We selected $g\simeq1.43377$ and $L=32{,}000$, and used these values with $\Delta t=0.5$ at every size in the scaling benchmark. This timestep is among the values tested by Goto {\it et~al.}~\cite{gotoHighperformanceCombinatorialOptimization2021}.

{\it Scaling benchmark---}The SB curve in Fig.~\ref{fig:scaling-comparison}(a) uses 100 instances at each size $N=100,150,\ldots,750$. Simulations use double precision. Success is the first configuration satisfying the ground-state energy criterion specified in the main text. We check this criterion after every integration update, and after each restart, so solutions found before the end of an attempt are included.

We report steps to solution as the total number of integration updates across all restart attempts up to the first successful configuration. The median and quartiles are the 50th, 25th, and 75th sorted values of the steps to solution among all 100 instances. Runs stop once at least 75 instances have been solved. Parameter-tuning costs are excluded from the steps to solution.

\subsection{Chaotic amplitude control}
\label{sec:sm-cac}

We use an implementation of the cubic chaotic amplitude control (CAC) equations introduced by Leleu {\it et~al.}~\cite{leleuDestabilizationLocalMinima2019}. Each spin is represented by a continuous amplitude $x_i\in\mathbb{R}$ and a positive control variable $e_i\in(0,\infty)$. We integrate their coupled dynamics using forward Euler updates,
\begingroup
\makeatletter
\let\smOriginalTagForm\tagform@
\renewcommand{\tagform@}[1]{\smOriginalTagForm{#1}}
\makeatother
\begin{equation}
\begin{aligned}
x_i^{(k+1)} &= x_i^{(k)}+\Delta t\Bigl[(p-1)x_i^{(k)}-\bigl(x_i^{(k)}\bigr)^3\\
&\qquad{}+c\,e_i^{(k)}\sum_{j\ne i}J_{ij}x_j^{(k)}\Bigr],\\
e_i^{(k+1)} &= e_i^{(k)}+\Delta t\,\beta\Bigl[A-\bigl(x_i^{(k)}\bigr)^2\Bigr]e_i^{(k)}.
\end{aligned}
\label{eq:sm-cac-updates}
\end{equation}
\endgroup
Here, $p$ is the pump parameter, $A>0$ is the squared target amplitude, and $\beta>0$ controls the adaptation rate of the control variables. The parameter $A$ sets a target for $x_i^2$. Both updates in Eq.~\eqref{eq:sm-cac-updates} are evaluated from the same state at step $k$, and the interaction acts on the continuous amplitudes. We use $c=g/(J_{\mathrm{rms}}\sqrt N)$, with the normalization $J_{\mathrm{rms}}$ in Eq.~\eqref{eq:sm-sb-normalization} defined for each instance, and a dimensionless gain $g>0$. We hold $p$, $g$, $A$, and $\beta$ fixed during each run.

At the beginning of each attempt, amplitudes $x_i$ are drawn independently from a Gaussian distribution with zero mean and standard deviation $10^{-4}$, and all control variables are initialized to $e_i=1$. After $L$ updates, unsolved instances are restarted with fresh amplitudes and unit controls. We impose no hard amplitude bounds or upper bounds on the control variables. Binary configurations are obtained by assigning $\sigma_i=+1$ when $x_i\geq0$ and $\sigma_i=-1$ otherwise. Energies are computed using the original couplings $J_{ij}$.

{\it Parameter tuning---}We tuned the four equation coefficients and the restart interval using WPE instances at $N=200$ and $\alpha=1$, with $\Delta t=0.05$ fixed during the search. We evaluated 400 candidate configurations using the multivariate tree-structured Parzen estimator implemented in Optuna~\cite{akibaOptunaNextgenerationHyperparameter2019}. The pump parameter was searched linearly over $p\in[-10,10]$. The gain, squared target amplitude, and control adaptation rate were searched logarithmically over $g\in[0.1,10]$, $A\in[0.01,4]$, and $\beta\in[0.001,1]$, respectively. The attempt length was selected from 100, 250, 500, 1,000, 2,000, and 5,000 updates.

Each candidate was evaluated on the same 100 training instances with a total budget of 5,000 integration updates per instance, including restarts. Candidates were ranked by the number of solved instances. The four best distinct configurations were then evaluated on a separate batch of 100 validation instances using the same budget and ranking criterion. We selected $p\simeq-7.71809$, $g\simeq9.42593$, $A\simeq0.166996$, $\beta\simeq0.0693774$, and $L=5{,}000$, and used these values with $\Delta t=0.05$ at every size in the scaling benchmark shown in Fig.~\ref{fig:scaling-comparison}(a).

{\it Scaling benchmark---}The CAC curve in Fig.~\ref{fig:scaling-comparison}(a) uses 100 instances at each size $N=100,200,\ldots,1600$. Simulations use double precision. Success is the first spin configuration satisfying the ground-state energy criterion specified in the main text. We check this criterion after every integration update, and after each restart, so solutions reached before the end of an attempt are included.

We define steps to solution as the total number of integration updates across all restart attempts up to the first successful configuration. The median and quartiles are the 50th, 25th, and 75th sorted values of the steps to solution among all 100 instances. Runs stop once at least 75 instances have been solved. Parameter-tuning costs are excluded from the reported steps to solution.

\subsection{Scaling fits}
\label{sec:sm-scaling-fits}

We fit the median steps to solution shown in Fig.~\ref{fig:scaling-comparison}(a,b) of the main text using power laws of the form \(AN^p\) for our spin-memory dynamics at the four smaller memory rates \(\gamma\), and functions of the form \(A\exp(bN^p)\) for PT, SB, CAC, and 
the memcomputing dynamics at \(\gamma=1\). We determine the fit parameters by least-squares fitting in logarithmic space, giving equal weight to the median steps to solution at each system size. The fitted coefficients and size ranges are presented in Table~\ref{tab:scaling-fits}.

We estimate the uncertainty in the memcomputing exponent in Fig.~\ref{fig:scaling-comparison}(a) using 20,000 bootstrap resamples~\cite{efronBootstrapMethodsAnother1979}. At each system size, we sample instances with replacement, keeping the number of instances in each batch fixed. We then recompute the median steps to solution and repeat the power-law fit over \(50\leq N\leq5000\). Unsolved instances are kept, and all resampled medians are computed from the available observations. The uncertainty of \(0.005\) is the standard deviation of the fitted exponents. It measures sampling uncertainty for the size range and the form of the fit.

The \(\gamma=0.02\) curves in panels (a) and (b) of Fig.~\ref{fig:scaling-comparison} share data over their common range but are fitted separately over different size ranges. Dashed extensions in panel (a) use the same coefficients as the corresponding solid curves.

\subsection{Numerical details for Fig.~\ref{fig:scaling-comparison}(c)}

We use WPE instances at \(\alpha=1\), with \(\kappa=50\), and the equations, initialization, and ground-state criterion specified in the main text. We integrate using forward Euler with \(\Delta t=0.25\) and double precision. For \(N=100\), \(200\), \(400\), \(800,\) and \(1600\), we use, respectively, 3200, 1600, 800, 400, and 200 instances per memory rate.

We calculate the order parameter defined in the main text using the mean number of steps to first reach a ground state. For each system size, we estimate \(R_0(N)\) from a linear fit of \(\gamma\mu(N,\gamma)\) versus \(\gamma\), using the three smallest values of \(\gamma \approx 0.00200\), \(0.00303\), and \(0.00458\). The intercept gives the estimated value at \(\gamma=0\).

Shaded bands show 95\% bootstrap confidence intervals obtained from 4,000 resamples of whole instances, refitting \(R_0(N)\) in each resample.

\begingroup
\begin{figure}[t]
\centering
\makebox[\columnwidth][l]{\hspace*{-4mm}\includegraphics[width=\columnwidth]{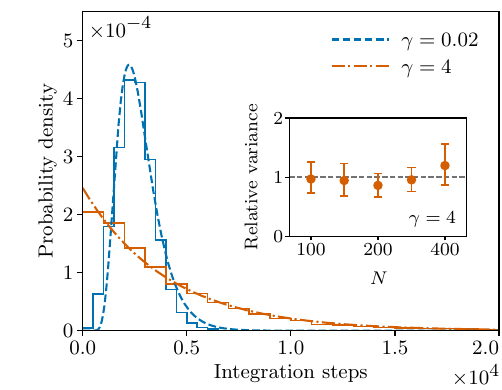}}
\caption{\textbf{Memory-rate dependence of TTS distributions.} The main panel shows distributions of the number of integration steps to first reach a ground state for 10,000 WPE instances per memory rate at \(N=100\) and \(\alpha=1\). Blue and orange histograms show \(\gamma=0.02\) and \(\gamma=4\), with bin widths of 500 and 1,000 steps, respectively. The dashed blue curve shows an inverse-Gaussian fit, and the dash-dotted orange curve shows an exponential fit. The empirical medians are 2,504 and 2,751 steps, respectively. The inset shows the relative variance at \(\gamma=4\) for \(N=100\), \(141\), \(200\), \(283\), and \(400\), with 200 WPE instances at \(\alpha=1\) per size, all successfully solved. Relative variance is the variance of TTS divided by its squared mean. Error bars show 95\% bootstrap confidence intervals. The gray dashed line marks unit relative variance. All simulations use forward Euler integration with \(\Delta t=0.25\).}
\label{fig:sm-memory-rate-distributions}
\end{figure}

\section{TTS distributions at different memory rates}
\label{sec:sm-solution-time-distributions}

Figure~\ref{fig:sm-memory-rate-distributions} compares the distributions of the number of integration steps needed to first reach a ground state at small and large memory rates. Although the two distributions have similar medians, their shapes differ substantially. At \(\gamma=0.02\), the distribution has a clear peak and is approximately described by an inverse Gaussian. At \(\gamma=4\), it is broader and approximately exponential. For the samples shown in the main panel, the relative variances are 0.13 and 0.99, respectively. Thus, the median alone does not capture the differences in search behavior between these two memory rates.

The inset shows the size dependence of the relative variance at \(\gamma=4\). Over \(N=100\)--\(400\), it remains of order one, with no clear decrease as the system grows. The fluctuations therefore remain comparable to the mean, showing no evidence of self-averaging over the investigated sizes. This contrasts with Fig.~\ref{fig:self-averaging}, where the relative variance decreases approximately as \(N^{-0.61}\) at \(\gamma=0.002\). The dashed line indicates unit relative variance, which is the value for an exponential distribution.

These observations connect the TTS statistics with the scaling behavior in Fig.~\ref{fig:scaling-comparison}(b). At small memory rates, power-law scaling of the median steps to solution is observed together with approximately inverse-Gaussian distributions and evidence of weak self-averaging. At larger memory rates, the exponential scaling observed at \(\gamma=1\) is associated with different TTS statistics as for \(\gamma=4\). These include an approximately exponential distribution at \(N=100\) and relative fluctuations that remain of order one over the measured sizes. These results suggest that the change in scaling behavior is associated with a change in both the distribution of solution times and their self-averaging properties.

\endgroup

\begingroup
\section{Ground-state search below \texorpdfstring{\(\alpha=1\)}{alpha=1}}
\label{sec:sm-alpha-below-one}

To study whether the scaling behavior observed in Fig.~\ref{fig:scaling-comparison}(a) extends below \(\alpha=1\), we also consider WPE instances at \(\alpha=0.9\). WPE instances become harder as \(\alpha\) decreases from 1 toward the peak of difficulty~\cite{hamzeWishartPlantedEnsemble2020}. Figure~\ref{fig:sm-alpha09-scaling} compares the median number of steps to first reach a ground state for the spin-memory dynamics and parallel tempering. Over the investigated ranges, the spin-memory results are consistent with power-law scaling, with a fitted exponent of \(1.53\), whereas the PT results are fitted by \(A\exp(bN^p)\), with \(p=0.61\). Thus, the qualitative difference between the fitted scaling forms persists at this smaller \(\alpha\), consistent with the observations of the main text over the tested system sizes.

Our tests also reveal a practical limitation of the spin-memory dynamics: successful ground-state search at smaller \(\alpha\) required substantially smaller memory rates. The simulations at \(\alpha=0.9\) use \(\gamma=2.5\times10^{-4}\), compared with \(\gamma=0.02\) in the main comparison at \(\alpha=1\) in Fig.~\ref{fig:scaling-comparison}(a). We have not determined how the required memory rate depends on the constraint density \(\alpha\) or system size. Smaller memory rates increase the computational cost. This is consistent with the approximately inverse dependence on \(\gamma\) observed for the mean number of steps at small memory rates for \(\alpha=1\), as discussed in the main text for Fig.~\ref{fig:scaling-comparison}(c). The resulting computational cost has prevented us from extending this study to the regime of peak difficulty with the current equations and computational resources.

Our purpose here is to study the collective dynamics and scaling behavior of a simple model with one type of memory variable per interaction. We do not claim that these equations are optimal for WPE instances or for Ising optimization in general. Developing alternative equations, including richer memory dynamics, to improve performance in the more difficult regime is left for future work.

\begin{figure}[t]
\centering
\makebox[\columnwidth][l]{\hspace*{-4mm}\includegraphics[width=\columnwidth]{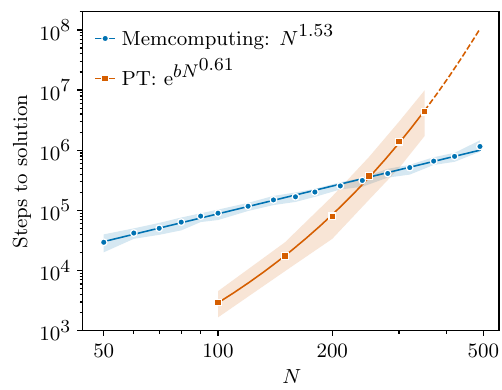}}
\caption{\textbf{Ground-state search at \(\alpha=0.9\).} Median steps to first reach a ground state for the spin-memory dynamics and parallel tempering (PT), using 100 WPE instances per system size. Shaded bands span the 25th--75th instance percentiles. The spin-memory simulations use \(\kappa=50\), \(\gamma=2.5\times10^{-4}\), and forward Euler integration with timestep \(\Delta t=0.5\). PT follows the implementation described in Sec.~\ref{sec:sm-pt}, with the temperature ladder calibrated at each size for \(\alpha=0.9\). Steps are counted as in the main text. Solid curves show fits of the form \(AN^p\) for the spin-memory dynamics, with \(A=75.28\) and \(p=1.533\), and \(A\exp(bN^p)\) for PT, with \(A=4.728\), \(b=0.3881\), and \(p=0.6093\), following the procedure described in Sec.~\ref{sec:sm-scaling-fits}. The dashed curve extrapolates the PT fit beyond its measured range.}
\label{fig:sm-alpha09-scaling}
\end{figure}
\endgroup

\section{Avalanche statistics}
\label{sec:sm-avalanche-grouping}

\begin{figure*}[t]
\centering
\makebox[\textwidth][l]{\hspace*{-2mm}\includegraphics[width=\textwidth]{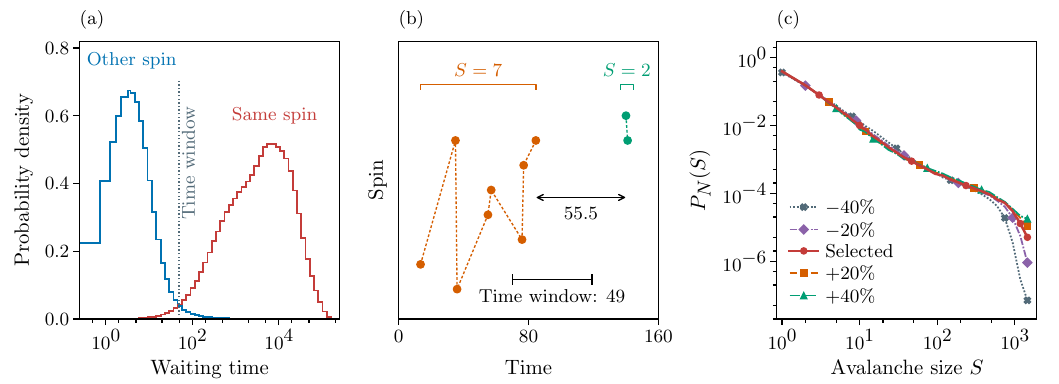}}
\caption{\textbf{Grouping spin flips into avalanches.} Results for \(N=1600\). All times are expressed in the time variable of the equations of motion. (a) Waiting-time distributions pooled over 100 instances. Densities are defined with respect to \(\log_{10}\tau_w\), where \(\tau_w\) is the waiting time. The vertical line indicates the measured time window \(w=49\). (b) Part of a trajectory showing two complete avalanches. The first contains eight flips of seven distinct spins and lasts 71 time units. The gap to the second avalanche is 55.5 time units, exceeding the time window. Dashed lines show links used to group flips. Different vertical positions represent different spins. (c) Normalized avalanche-size distributions for the measured time window \(w\) and relative changes of \(\pm20\%\) and \(\pm40\%\) of \(w\).}
\label{fig:sm-avalanche-methods}
\end{figure*}

\subsection{Grouping spin flips into avalanches}
\label{sec:sm-avalanche-grouping-method}

The avalanche-size distributions in Fig.~\ref{fig:avalanche-statistics} of the main text are obtained by grouping spin flips using a time window determined from the waiting-time statistics. We emphasize that we do not adjust this time window to obtain a power law, an exponent of \(3/2\), or a collapse of the distributions.

All waiting times, avalanche durations, and time windows are measured in the time variable of the equations of motion. For each observed flip, we measure the time until the same spin flips again and the time until a different spin flips. A simultaneous flip of another spin gives a waiting time of zero. To compare these two waiting times, we use only flips for which both events are observed during the trajectory. We pool these measurements across instances at each system size. Writing their cumulative distributions as \(F_{\mathrm{same}}\) and \(F_{\mathrm{other}}\), we determine the time window as
\begin{equation*}
w=\operatorname*{arg\,max}_{u\in\mathcal T}
\left[F_{\mathrm{other}}(u)-F_{\mathrm{same}}(u)\right],
\end{equation*}
where \(\mathcal T\) contains the observed waiting times. This rule separates the shorter waits between flips of different spins from the longer waits between repeated flips of the same spin. For \(N=1600\), the resulting time window is \(w=49\), shown in Fig.~\ref{fig:sm-avalanche-methods}(a).

We then group all observed flips during a given trajectory according to the following rule. Two flips are linked when they involve different spins and are separated by at most \(w\) in time. Flips connected directly or through a sequence of links form one avalanche. Its size \(S\) counts distinct participating spins, so repeated flips do not increase the size \(S\). A sequence of these links can also produce an avalanche lasting longer than the time window, as illustrated in Fig.~\ref{fig:sm-avalanche-methods}(b).

To obtain the distributions in Fig.~\ref{fig:avalanche-statistics} of the main text, we pool avalanche counts across instances at fixed system size \(N\). Sizes \(S\leq10\) are counted separately, while larger sizes are grouped into logarithmic bins. We divide each bin count by the total number of avalanches and the number of integer sizes covered by the bin.

We simulate the dynamics at \(\gamma=0.001\), detecting flips after each integration step of \(\Delta t=0.5\). We discard the first 100 steps and measure activity until the first ground-state visit or the end of the simulation. For \(N=100\), \(200\), \(400\), \(800,\) and \(1600\), we use 1600, 800, 400, 200, and 100 instances, respectively.

Figure~\ref{fig:sm-avalanche-methods}(c) repeats the grouping at \(N=1600\) after changing the measured time window by \(\pm20\%\) and \(\pm40\%\). The normalized distributions stay similar over much of their range, although avalanche counts and tails change. This indicates the robustness of the approximate power-law behavior in Fig.~\ref{fig:avalanche-statistics} to large changes in the time window.

\begin{figure*}[t]
\centering
\makebox[\textwidth][l]{\hspace*{-2mm}\includegraphics[width=\textwidth]{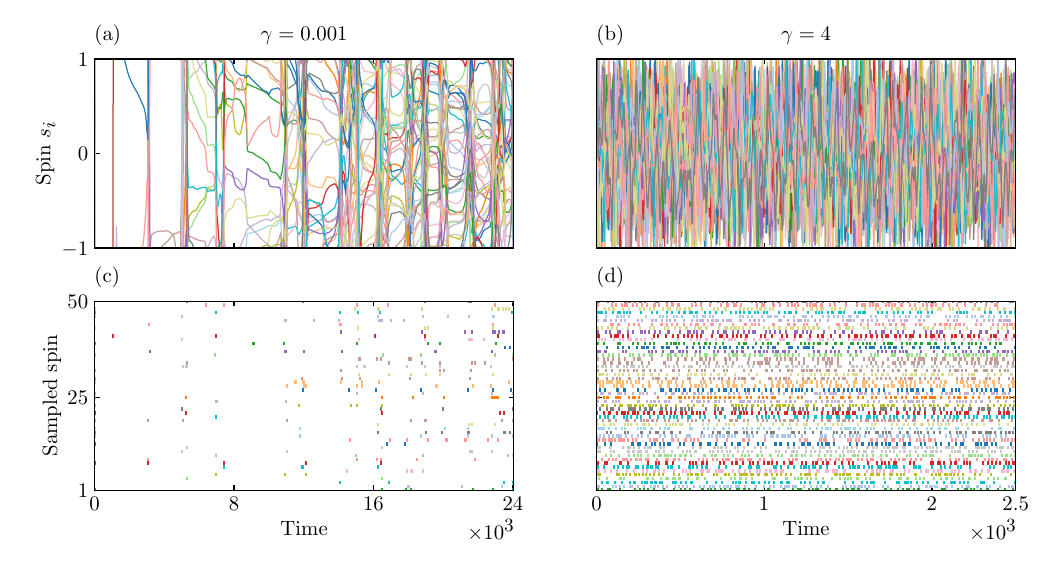}}
\begingroup
\caption{\textbf{Memory-rate dependence of spin trajectories and flip activity.} Results for \(N=200\), \(\alpha=1\), with \(\gamma=0.001\) in (a,c) and \(\gamma=4\) in (b,d). Both runs use forward Euler integration with \(\Delta t=0.25\). (a,b) Continuous trajectories of the same 50 (out of 200) sampled spins. (c,d) Corresponding flip events. Each row identifies one sampled spin,  numbered 1--50 for display, and each mark denotes a sign change detected after an integration step. Colors match the trajectories above. Time is expressed in the time variable of the equations of motion.}
\label{fig:sm-memory-rate-avalanche-separation}
\endgroup
\end{figure*}

\begingroup
\subsection{Memory-rate dependence of avalanche separation}
\label{sec:sm-avalanche-separation}

Our avalanche analysis groups spin flips according to their time separations. The fully connected model has no underlying spatial geometry, so neighboring sites and spatial propagation cannot be used to identify events as they can on a lattice. Interpreting the resulting groups as individual avalanches therefore requires clear separation between bursts of activity.

Figure~\ref{fig:sm-memory-rate-avalanche-separation} shows continuous spin trajectories in (a,b) and the corresponding flip events in (c,d). At \(\gamma=0.001\), episodes of collective spin motion are separated by intervals of relatively little flip activity. These intervals help identify avalanche boundaries, group flips into separate events, and count the distinct spins in each event. They also allow changes in the time window without necessarily merging neighboring bursts. Consistent with this picture, the avalanche-size distributions at \(N=1600\) remain similar over much of their range when the time window is varied by up to \(\pm40\%\) [Fig.~\ref{fig:sm-avalanche-methods}(c)].

At \(\gamma=4\), flip activity is more persistent and separate bursts are less apparent. Successive links within the time window can then merge ongoing activity into extended groups with no clear boundaries. Our method is therefore suited to the small-\(\gamma\) regime with well-separated bursts. When this separation is lost at larger memory rates, it becomes unclear where one avalanche ends and the next begins.
\par
\endgroup

\subsection{Power-law fit}
\label{sec:sm-avalanche-power-law-fit}

We fit the avalanche-size distribution at \(N=1600\) shown in Fig.~\ref{fig:avalanche-statistics} of the main text. We estimate the exponent by maximum likelihood using avalanche sizes \(1\leq S\leq400\), before logarithmic binning. This gives \(\tau=1.517\pm0.004\). The uncertainty is the standard deviation of the fitted exponent obtained by bootstrap resampling whole instances and repeating the fit over the same size range. This fitted exponent depends on the fitting range and describes the slope over the sizes included in the fit. However, notice that for the scaling comparison in the inset of Fig.~\ref{fig:avalanche-statistics}, we use the mean-field reference exponent \(3/2\), without tuning it. Plotting \(S^{3/2}P_N(S)\) against \(S/N\) thus gives good overlap across system sizes over an intermediate range, with some deviations at larger sizes. These observations support finite-size scaling consistent with the mean-field exponent \(3/2\).

\begin{figure}[t]
\centering
\makebox[\columnwidth][c]{\hspace*{-4mm}\includegraphics[width=85mm]{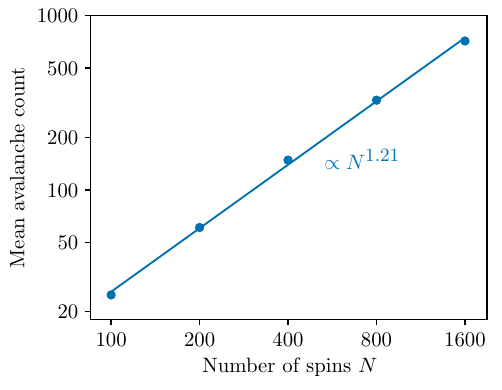}\hspace*{4mm}}
\begingroup
\caption{\textbf{Number of avalanches before the first solution.} Mean avalanche count from the same spin-flip recordings used for Fig.~\ref{fig:avalanche-statistics}, with \(\alpha=1\), \(\gamma=0.001\), and integration timestep \(\Delta t=0.5\). Avalanches are identified using the procedure described in Sec.~\ref{sec:sm-avalanche-grouping-method}. Counts exclude the first 100 integration steps and include the first ground-state visit. Means use 1584, 792, 396, 198, and 100 successfully solved instances at \(N=100\), \(200\), \(400\), \(800\), and \(1600\), respectively. Error bars show 95\% whole-instance bootstrap confidence intervals and are smaller than the markers. The solid line is a power-law fit with exponent \(1.211\pm0.004\).}
\label{fig:sm-avalanche-count}
\endgroup
\end{figure}

\begingroup
\subsection{Number of avalanches before the first solution}

In the instanton interpretation discussed in the main text, collective spin transitions reflect motion between saddle points with decreasing number of unstable directions. Motivated by this picture, we count the avalanches observed before the first ground-state visit, using the same spin-flip recordings used for Fig.~\ref{fig:avalanche-statistics} and the grouping procedure described above. After excluding the initial transient (the first 100 integration steps), the mean count over successfully solved instances grows approximately as a power law, with a fitted exponent of \(1.211\pm0.004\) over \(100\leq N\leq1600\) [Fig.~\ref{fig:sm-avalanche-count}]. The growth is slightly faster than linear and substantially slower than quadratic over the investigated range.

The full spin-memory phase space contains \(N+E\) variables, where \(E=N(N-1)/2\) is the number of edges. Although this dimension grows quadratically with \(N\), it gives only an upper bound on the number of unstable directions. The structure of our equations limits the number of nonzero eigenvalues of the Jacobian. Since the memory equations~(\ref{eq:spin-memory-dynamics-1}) depend only on the spins, the Jacobian away from the bounds on the spins and memories has the form
\begin{equation*}
\mathcal J=
\begin{pmatrix}
A&B\\
C&0
\end{pmatrix},
\qquad
\operatorname{rank}\mathcal J\leq2N,
\end{equation*}
where the matrix \(A\) has size \(N\times N\), \(B\) size \(N\times E\), and \(C\) size \(E\times N\). Thus, at most \(2N\) eigenvalues can be nonzero, and the quadratic number of memories does not imply a quadratic number of linearly unstable directions.

This argument applies away from the bounds on the spins and memories. It does not account for changes in stability when variables reach or leave their bounds. If the search follows an instanton sequence with decreasing unstable indices captured by these linearizations, the sequence would contain at most \(2N\) transitions~\cite{diventraDigitalMemcomputingLogic2019}. This provides a possible connection between the equation structure and the observed growth of avalanche counts.
\par
\endgroup

\begin{figure*}[t]
\centering
\includegraphics[width=\textwidth]{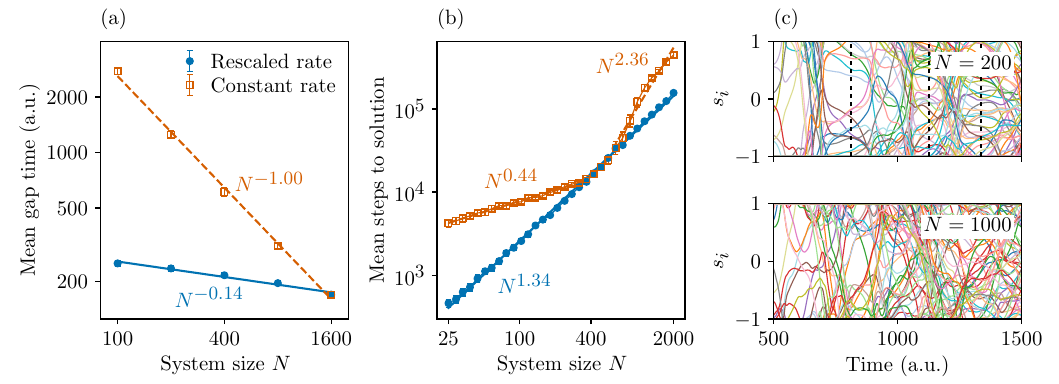}
\begingroup
\caption{\textbf{Memory-rate normalization and avalanche separation.} Memcomputing dynamics with (blue circles) and without (orange squares) the factor \(1/N\) in the memory dynamics of the main text, for WPE instances at \(\alpha=1\). (a) Mean time from the end of one avalanche to the start of the next, pooled across instances. We use \(\gamma=0.001\) with the normalization and \(\gamma=0.001/1600\) without it, with \(\Delta t=0.5\). The two curves share the same data at \(N=1600\). (b) Mean integration steps to first reach a ground state, with 100 instances per size, all successfully solved. We use \(\gamma=0.02\) with the normalization and \(\gamma=5\times10^{-5}\) without it, with \(\Delta t=0.25\). Curves in (a,b) show power-law fits, with exponents indicated on the figure, and error bars show 95\% confidence intervals. (c) Continuous spin trajectories at \(N=200\) and \(N=1000\), using the same parameters as the constant-rate curve in (b). Each plot shows 100 randomly selected spins over the same time interval. Black dashed lines are visual guides only. Times in (a,c) are expressed in the time variable of the equations of motion.}
\label{fig:sm-memory-rate-normalization}
\endgroup
\end{figure*}

\begingroup
\subsection{Memory-rate normalization}
\label{sec:sm-memory-rate-normalization}

The factor \(1/N\) in the memory dynamics reduces the memory rate as the system grows. To study its effect, we compare the dynamics used in the main text with a version in which this factor is removed. In each case, we hold \(\gamma\) fixed across system sizes, using the values specified in Fig.~\ref{fig:sm-memory-rate-normalization}.

For Fig.~\ref{fig:sm-memory-rate-normalization}(a), we identify avalanches using the procedures described above to determine the time window and group spin flips, including single-spin avalanches. We determine the time window separately for each system size and rate choice. Within each trajectory, the gap time is defined as the interval between the last spin flip of one avalanche and the first spin flip of the next one. We compute the mean by pooling these gaps across instances at each size and rate choice.

For the normalized dynamics (rescaled rate) in Fig.~\ref{fig:sm-memory-rate-normalization}(a), we use \(\gamma=0.001\) and \(\Delta t=0.5\), the same as in the avalanche analysis of Fig.~\ref{fig:avalanche-statistics}. Without the normalization, the mean gap time decreases approximately as \(N^{-1.00}\). Including the factor \(1/N\) substantially reduces this size dependence, giving a fit proportional to \(N^{-0.14}\). The gap time therefore remains approximately constant over the investigated sizes. These observations motivate the normalization used in the main text.

The normalization also affects the size dependence of the ground-state search. Figure~\ref{fig:sm-memory-rate-normalization}(b) compares the number of steps required to reach a ground state with and without the normalization. We report the mean, as in Fig.~\ref{fig:scaling-comparison}(c), rather than the median used in Fig.~\ref{fig:scaling-comparison}(a,b). The reason is that, as the distribution of solution times changes, the median can shift sharply, while the mean can vary more smoothly. All 100 instances are solved at every size for both rate choices.

With the normalization, the mean number of steps is approximately described by a single power law proportional to \(N^{1.34}\) over \(25\leq N\leq2000\). This exponent is similar to that of the median step count in Fig.~\ref{fig:scaling-comparison}(a), which follows approximately \(N^{1.37}\) up to \(N=5000\). Without the normalization, the mean step count initially grows more slowly with size, with a fit proportional to \(N^{0.44}\), followed by steeper growth at larger sizes. A fit over the larger sizes gives \(N^{2.36}\). Despite their smaller initial exponent, the constant-rate dynamics do not require fewer steps at small or large sizes. At the larger sizes, the normalized dynamics require increasingly fewer steps than the constant-rate dynamics over the measured range.

For panel (a), we use 160, 80, 40, 20, and 10 instances at \(N=100\), \(200\), \(400\), \(800\), and \(1600\), respectively. We discard the first 100 integration steps and record activity until the first ground-state visit or the end of the simulation. Confidence intervals use 1,000 whole-instance resamples with the grouping windows held fixed. In panel (b), the fits use all sizes for the rescaled rate and the ranges \(N\leq400\) and \(N\geq600\) separately for the constant rate.

Figure~\ref{fig:sm-memory-rate-normalization}(c) illustrates the change in spin activity for the constant-rate dynamics studied in panel (b). At \(N=200\), distinct episodes of collective spin motion (avalanches) remain visually apparent. At \(N=1000\), the activity appears more continuous, consistent with the separation between avalanches being reduced.

A possible interpretation of the crossover from \(N^{0.44}\) to \(N^{2.36}\) in the constant-rate scaling follows from the distinction between the time spent near saddle points and the time spent moving between them in memcomputing dynamics~\cite[Sec.~12.3.1]{diventraMemComputingFundamentalsApplications2022}. The decreasing time gaps between avalanches may indicate shorter residence near saddle points. If this residence time becomes comparable to the duration of collective transitions, the time spent in these transitions may represent a larger fraction of the solution time. Different size dependences of these two times could therefore contribute to the change in scaling of the mean number of steps to solution observed in Fig.~\ref{fig:sm-memory-rate-normalization}(b).

\par
\endgroup

\begingroup
\color{black} 
\makeatletter
% Do not repeat author notes or the main bibliography's bookkeeping label.
\let\@FMN@list\@empty
\let\NAT@bibsetnum\NATx@bibsetnum
\let\sm@label\label
\def\label#1{\sm@label{supp.#1}}
\makeatother
\putbib[refs]
\endgroup
\end{bibunit}

\clearpage
\end{document}